%% file: apstemplate.tex
\documentclass[%
superscriptaddress, amsmath, amssymb, aps, prd, reprint, makecell,
floatfix
]{revtex4-2}

\usepackage{orcidlink}
\usepackage{graphicx}
\usepackage{dcolumn}
\usepackage{bm}
\usepackage{comment}
\usepackage{xcolor} 
\colorlet{mdtBlue}{blue!50!black}
\usepackage{hyperref}
\hypersetup{
    colorlinks=true,
    linkcolor=mdtBlue,
    citecolor=mdtBlue,
    filecolor=black,
    urlcolor=mdtBlue
}
\usepackage{amsmath}
\usepackage{physics}
\usepackage{graphicx}
\usepackage{multirow}
\usepackage{tabularx}
\usepackage{adjustbox}
\usepackage{siunitx}
\usepackage{listings}
\usepackage{array}
\usepackage{url}
\usepackage{cleveref}
\usepackage{multirow}
\usepackage{makecell}
\usepackage{tikz}
\usetikzlibrary{backgrounds}
\usepackage{soul} 
\usepackage[small]{caption}
\usepackage[small]{ragged2e}
\usepackage[subrefformat=parens]{subcaption}
\renewcommand{\figurename}{Figure}
\renewcommand{\tablename}{Table}
\renewcommand{\thetable}{\arabic{table}}
\usepackage{CJKutf8}

\newcommand{\x}{\times}
\newcommand{\add}[1]{\textcolor{black}{#1}}

\begin{document}


\title{Measurement of the all-particle energy spectrum of cosmic rays with the ALPAQUITA air shower observatory}


\author{M.~Anzorena\,\orcidlink{0000-0002-7415-3611}}
\affiliation{Institute for Cosmic Ray Research, The University of Tokyo, 277-8582, Kashiwa, Japan}

\author{{H.~Asuke}}
\affiliation{Institute for Cosmic Ray Research, The University of Tokyo, 277-8582, Kashiwa, Japan}

\author{E.~de~la~Fuente\,\orcidlink{0000-0001-9643-4134}}
\affiliation{Institute for Cosmic Ray Research, The University of Tokyo, 277-8582, Kashiwa, Japan}
\affiliation{Departamento de Fisica, CUCEI, Universidad de Guadalajara, Blvd. Marcelino Garc\'{i}a Barrag\'{a}n \#1421, esq Calzada Ol\'{i}mpica, C.P., 44430, Guadalajara, Jalisco, Mexico}
\affiliation{Doctorado en Tecnolog\'{i}as de la Informaci\'{o}n, CUCEA, Universidad de Guadalajara, Zapopan, M\'{e}xico}

\author{K.~Fujita\,\orcidlink{0009-0006-8756-3333}}
\email{f-keitaro@osakac.ac.jp}
\affiliation{Faculty of Engineering, Osaka Electro-Communication University, 572-8530, Neyagawa, Osaka, Japan}

\author{R.~Garcia\,\orcidlink{0000-0002-1172-8289}}
\affiliation{RIKEN, 351-0198, Wako, Saitama, Japan}

\author{Y.~Hayashi\,\orcidlink{0000-0002-0890-0607}}
\affiliation{Department of Science and Technology, Shinshu University, 390-8621, Matsumoto, Nagano, Japan}

\author{K.~Hibino\,\orcidlink{0000-0001-9259-6371}}
\affiliation{Faculty of Engineering, Kanagawa University, 221-8686, Yokohama, Kanagawa, Japan}


\author{{J.~Hochido}}
\affiliation{Faculty of Engineering, Yokohama National University, 240-8501, Yokohama, Kanagawa, Japan}

\author{N.~Hotta}
\affiliation{Utsunomiya University, 321-8505, Utsunomiya, Tochigi, Japan}

\author{G.~Imaizumi\,\orcidlink{0009-0008-1942-4061}}
\affiliation{Institute for Cosmic Ray Research, The University of Tokyo, 277-8582, Kashiwa, Japan}

\author{Y.~Katayose}
\affiliation{Faculty of Engineering, Yokohama National University, 240-8501, Yokohama, Kanagawa, Japan}

\author{C.~Kato\,\orcidlink{0000-0002-4913-8225}}
\affiliation{Department of Physics, Shinshu University, 390-8621, Matsumoto, Nagano, Japan}

\author{S.~Kato}
\affiliation{Department of Physics, Kyoto University, 606-8502, Kyoto, Japan}

\author{T.~Kawashima}
\affiliation{Advanced ICT Research Institute, National Institute of Information and Communications Technology, 184-8795, Koganei, Japan}

\author{K.~Kawata\,\orcidlink{0000-0001-6332-2005}}
\affiliation{Institute for Cosmic Ray Research, The University of Tokyo, 277-8582, Kashiwa, Japan}

\author{M.~Kobayashi}
\affiliation{Faculty of Engineering, Yokohama National University, 240-8501, Yokohama, Kanagawa, Japan}

\author{S.~Kobayashi}
\affiliation{Department of Physics, Shinshu University, 390-8621, Matsumoto, Nagano, Japan}

\author{T.~Koi}
\affiliation{College of Engineering, Chubu University, 487-8501, Kasugai, Aichi, Japan}

\author{H.~Kojima}
\affiliation{Chubu Innovative Astronomical Observatory, Chubu University, 487-8501, Kasugai, Aichi, Japan}

\author{P.~Miranda}
\affiliation{Instituto de Investigaciones F\'{i}sicas, Universidad Mayor de San Andres, 8635, La Paz, Bolivia}

\author{S.~Mitsuishi}
\affiliation{Department of Physics, Shinshu University, 390-8621, Matsumoto, Nagano, Japan}

\author{A.~Mizuno}
\affiliation{Institute for Cosmic Ray Research, The University of Tokyo, 277-8582, Kashiwa, Japan}

\author{K.~Munakata\,\orcidlink{0000-0002-2131-4100}}
\affiliation{Department of Physics, Shinshu University, 390-8621, Matsumoto, Nagano, Japan}

\author{Y.~Nakamura}
\affiliation{Institute for Cosmic Ray Research, The University of Tokyo, 277-8582, Kashiwa, Japan}

\author{M.~Nishizawa}
\affiliation{National Institute of Informatics, 101-8430, Chiyoda, Tokyo, Japan}


\author{S.~Ogio}
\affiliation{Institute for Cosmic Ray Research, The University of Tokyo, 277-8582, Kashiwa, Japan}

\author{M.~Ohishi\,\orcidlink{0000-0002-5056-0968}}
\affiliation{Institute for Cosmic Ray Research, The University of Tokyo, 277-8582, Kashiwa, Japan}

\author{M.~Ohnishi}
\affiliation{Institute for Cosmic Ray Research, The University of Tokyo, 277-8582, Kashiwa, Japan}


\author{A.~Oshima}
\affiliation{Graduate School of Engineering, Chubu University, 487-8501, Kasugai, Aichi, Japan}
\affiliation{College of Engineering, Chubu University, 487-8501, Kasugai, Aichi, Japan}

\author{M.~Raljevic}
\affiliation{Instituto de Investigaciones F\'{i}sicas, Universidad Mayor de San Andres, 8635, La Paz, Bolivia}

\author{H.~Rivera}
\affiliation{Instituto de Investigaciones F\'{i}sicas, Universidad Mayor de San Andres, 8635, La Paz, Bolivia}

\author{T.~Saito}
\affiliation{Tokyo Metropolitan College of Industrial Technology, 116-8523, Arakawa, Tokyo, Japan}

\author{T.~Sako\,\orcidlink{0000-0002-2589-8561}}
\affiliation{Institute for Cosmic Ray Research, The University of Tokyo, 277-8582, Kashiwa, Japan}

\author{T.~K.~Sako\,\orcidlink{0000-0002-7003-6493}}
\affiliation{Department of Information and Electronics, Nagano Prefectural Institute of Technology, 386-1211, Ueda, Nagano, Japan}

\author{S.~Shibata\,\orcidlink{0000-0003-1462-6365}}
\affiliation{Chubu Innovative Astronomical Observatory, Chubu University, 487-8501, Kasugai, Aichi, Japan}

\author{A.~Shiomi}
\affiliation{College of Industrial Technology, Nihon University, 275-8576, Narashino, Chiba, Japan}

\author{M.~Subieta}
\affiliation{Instituto de Investigaciones F\'{i}sicas, Universidad Mayor de San Andres, 8635, La Paz, Bolivia}

\author{F.~Sugimoto}
\affiliation{Institute for Cosmic Ray Research, The University of Tokyo, 277-8582, Kashiwa, Japan}

\author{N.~Tajima}
\affiliation{RIKEN, 351-0198, Wako, Saitama, Japan}

\author{W.~Takano}
\affiliation{Faculty of Engineering, Kanagawa University, 221-8686, Yokohama, Kanagawa, Japan}

\author{Y.~Takeyama}
\affiliation{Faculty of Engineering, Yokohama National University, 240-8501, Yokohama, Kanagawa, Japan}

\author{M.~Takita}
\affiliation{Institute for Cosmic Ray Research, The University of Tokyo, 277-8582, Kashiwa, Japan}

\author{N.~Tamaki\,\orcidlink{0009-0005-8974-2661}}
\affiliation{Institute for Cosmic Ray Research, The University of Tokyo, 277-8582, Kashiwa, Japan}

\author{Y.~Tameda\,\orcidlink{0000-0001-9750-5440}}
\affiliation{Faculty of Engineering, Osaka Electro-Communication University, 572-8530, Neyagawa, Osaka, Japan}

\author{{H.~Tanaka}}
\affiliation{Department of Information and Electronics, Nagano Prefectural Institute of Technology, 386-1211, Ueda, Nagano, Japan}

\author{K.~Tanaka}
\affiliation{Hiroshima City University, Hiroshima, Japan}

\author{{Y.~Terakado}}
\affiliation{Faculty of Engineering, Yokohama National University, 240-8501, Yokohama, Kanagawa, Japan}

\author{R.~Ticona}
\affiliation{Instituto de Investigaciones F\'{i}sicas, Universidad Mayor de San Andres, 8635, La Paz, Bolivia}

\author{H.~Tsuchiya\,\orcidlink{0000-0002-5581-0006}}
\affiliation{{Nuclear Science and Engineering Center}, Japan Atomic Energy Agency, 319-1195, Tokai-mura, Ibaraki, Japan}

\author{Y.~Tsunesada}
\affiliation{Graduate School of Science, Osaka Metropolitan University, 558-8585, Osaka, Japan}
\affiliation{Nambu Yoichiro Institute for Theoretical and Experimental Physics, Osaka Metropolitan University, 558-8585, Osaka, Japan}

\author{S.~Udo}
\affiliation{Faculty of Engineering, Kanagawa University, 221-8686, Yokohama, Kanagawa, Japan}


\author{Y.~Yamanaka}
\affiliation{Institute for Cosmic Ray Research, The University of Tokyo, 277-8582, Kashiwa, Japan}

\author{K.~Yamazaki}
\affiliation{College of Engineering, Chubu University, 487-8501, Kasugai, Aichi, Japan}

\author{Y.~Yokoe}
\affiliation{Institute for Cosmic Ray Research, The University of Tokyo, 277-8582, Kashiwa, Japan}

\collaboration{ALPACA Collaboration}


\date{\today}

\begin{abstract}
The Andes Large area PArticle detector for Cosmic-ray physics and Astronomy (ALPACA) experiment is a ground-based air shower observatory designed to measure cosmic rays and $\gamma$ rays in the multi-TeV to PeV energy range.
The ALPAQUITA surface array, corresponding to a quarter-scale configuration of the full ALPACA array, {has been in operation since 2023.}
Using 240 days of data, we measured the all-particle cosmic-ray energy spectrum in the energy range from 10 to 300\,TeV.
The measured spectrum exhibits a clear spectral softening around 30\,TeV.
A double-break structure is favored over a single-break scenario, with an additional spectral feature appearing around 90\,TeV.
The first spectral feature around 30\,TeV remains visible for all primary flux models examined in this work, whereas the significance of the second feature around 90\,TeV depends on the assumed energy spectra of the individual primary mass components used in the simulation and unfolding.
When a model incorporating recent measurements of individual primary spectra is adopted, the data favor a double-break structure, while alternative assumptions reduce the significance of the second feature.
Aside from this model dependence, the spectral structures are robust against other systematic effects.
The observed features may be associated with structures in the spectra of light primary components, although further studies are required for a quantitative interpretation.
\end{abstract}


\maketitle

\input{mainContext}

\bibliographystyle{apsrev4-1}
\bibliography{sample701}

\end{document}

%% file: mainContext.tex
\section{Introduction}
\label{sec:intro}

Direct measurements of low-energy cosmic rays by space-based detectors have significantly advanced our understanding of the primary energy spectra of individual {mass} components.
These observations have established a rigidity-dependent behavior with a hardening around $\sim$300\,GV and a softening near $\sim$10\,TV in rigidity\,\citep{bib:AMSproton, bib:AMShelium, bib:AMS2017, bib:CALET2019proton,  bib:CALET2020, bib:CALET2021, bib:CALET2022proton, bib:CALET2023, bib:DAMPE2019proton, bib:DAMPE2021helium, bib:DAMPE2025}.
More recently, a second hardening in the proton spectrum has been reported at $\sim$150\,TV~\citep{bib:GRAPES3, bib:LHAASOproton}, suggesting further complexity in the acceleration and propagation processes of Galactic cosmic rays.

As a consequence, the all-particle spectrum exhibits similar structures.
Around $\sim$30\,TeV, {a} spectral softening has been reported by direct measurements with NUCLEON~\citep{bib:NUCLEON}.
More recently, similar features have been reported by CALET~\citep{bib:CALETall} and DAMPE~\citep{bib:DAMPEall} in preliminary form.
On the other hand, indirect measurements of the all-particle spectrum in this energy region have so far been achieved only by the HAWC observatory~\citep{bib:HAWC}, which reported a spectral softening at approximately 40\,TeV.

In the TeV to hundreds of TeV energy range, the cosmic-ray flux remains accessible to space-based instruments while high-altitude air shower arrays begin to operate efficiently.
As a result, this region represents the only energy range where direct and indirect measurements can be directly compared.
Such an overlap provides a valuable opportunity for cross-checks and cross-calibration between different experimental approaches, enabling improved understanding of systematic uncertainties.

The Andes Large area PArticle detector for Cosmic-ray physics and Astronomy (ALPACA) is a new high-altitude air shower observatory being constructed in Bolivia, South America.
The primary scientific goal of ALPACA is the observation of sub-PeV $\gamma$ rays from the southern sky, including the Galactic Center region.
As a prototype of the full-scale observatory, the ALPAQUITA air shower array, consisting of one-quarter of the planned surface detector array, has been in continuous operation since 2023.

In this paper, we present the first measurement of the all-particle cosmic-ray spectrum in the energy range from 10\,TeV to 300\,TeV using data collected with the ALPAQUITA air shower array.
The analysis includes event reconstruction, energy estimation, acceptance evaluation, and unfolding to correct for air shower and detector effects.
The resulting spectrum is compared with previous measurements, and the associated systematic uncertainties are discussed.

\begin{figure*}[t]
\centering
\includegraphics[width=0.7\linewidth]{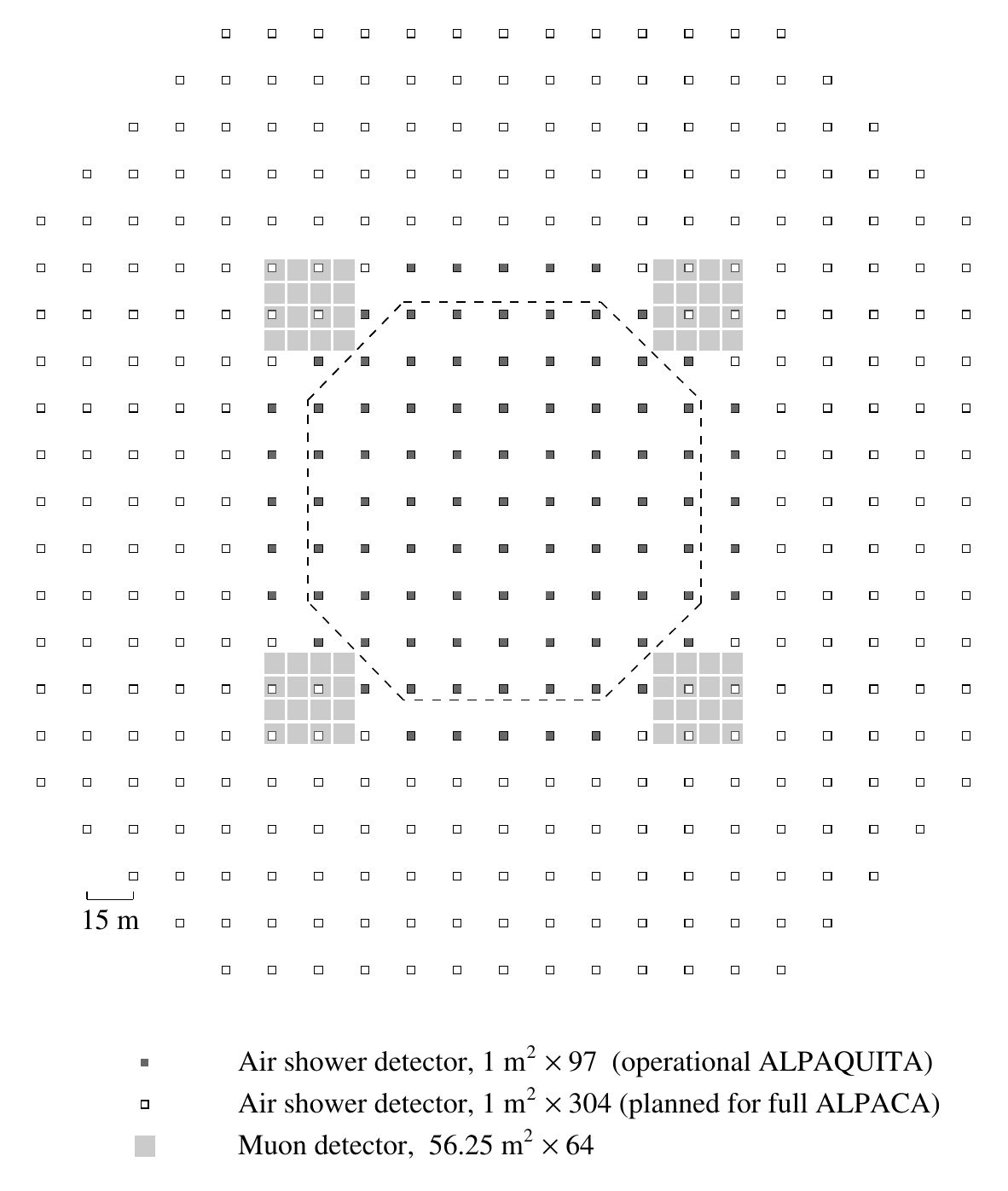}
\caption{\justifying{Detector layout of the ALPACA observatory. Filled squares show the positions of the currently operating ALPAQUITA air shower detectors, while open squares indicate air shower detectors planned for deployment in the full ALPACA configuration. Gray filled squares represent the planned locations of underground muon detectors. The dashed line outlines the inner array region used for event selection in this work.}}
\label{fig:detectorMap}
\end{figure*}

\section{The ALPACA Observatory}
\label{sec:obs}
The ALPACA is a ground-based air shower observatory under construction on the Chacaltaya plateau in Bolivia (located at $16^\circ23'\,\mathrm{S},\ 68^\circ08'\,\mathrm{W}$) at an altitude of approximately 4,740\,m above sea level.
The primary scientific goals of ALPACA are to measure $\gamma$ rays and cosmic rays above 100\,TeV and to clarify the origin of Galactic cosmic rays by identifying PeVatron sources through high-statistics observations in the southern sky.
At the same time, the high-altitude location significantly enhances the detection efficiency for lower-energy air showers by reducing the atmospheric overburden, providing sensitivity down to the tens-of-TeV energy range.

The full ALPACA array is planned to consist of a surface air shower detector array covering roughly 83,000\,m$^{2}$ and an underground muon detector array covering approximately 3,600\,m$^{2}$ designed to improve $\gamma$/hadron separation and mass {separation} capabilities.
The surface air shower detector array will comprise 401 detectors, as shown in Fig.\,\ref{fig:detectorMap}.
The air shower array employs plastic scintillation counters with an effective area of 1\,m$^{2}$ and a scintillator thickness of 5\,cm, with a 5\,mm thick lead converter placed on top to enhance sensitivity to secondary electromagnetic particles.

As an initial phase toward the full observatory, the ALPAQUITA array has been deployed and has been operating since 2023.
The ALPAQUITA array{, shown as the filled squares in Fig.\,\ref{fig:detectorMap}}, consists of 97 scintillation detectors arranged on a 15\,m grid, corresponding to one quarter of the full ALPACA surface detector array.

Each scintillation counter is enclosed in an inverted pyramidal stainless-steel box, in which the scintillation light is collected by a single 2-inch photomultiplier tube (PMT) mounted at the bottom.
The detector measures both the arrival time and the particle density of air shower particles.
The data-acquisition system of ALPAQUITA is based on the system developed for the Tibet AS$\gamma$ experiment and employs the same basic signal-processing scheme~\cite{bib:SeiKatoPhD}.
The analog signal from each PMT is processed by a discriminator--delay with charge-to-time converter module to obtain the arrival timing and the number of air shower particles detected by each scintillation detector.
The timing information is recorded by a time-to-digital converter (TDC) with a resolution of 0.1\,ns per count, while the integrated charge is converted into a pulse width by an MQT300A charge-to-time converter~\cite{bib:MQT300} and recorded by the same TDC.
The signal distribution for a single charged particle peaks at approximately $10$\,pC, with a width of about $3$\,pC.
The detector and readout response is approximately linear up to about 30 particles per counter, above which signal saturation occurs.

An event trigger is issued when any four scintillation detectors record signals corresponding to more than 0.6 particles within a coincidence time window of 600\,ns.
Under typical operating conditions {with this any-four trigger condition,} the resulting trigger rate is approximately {3}00\,Hz.

The performance of the air shower detectors is monitored and calibrated using two independent calibration procedures.
The first procedure, referred to as the calibration of cable lengths, is designed to measure the effective signal propagation speed in the signal cables and their temperature dependence.
This calibration is performed every 20 minutes by injecting test pulses from a pulse generator and measuring the time difference between the directly transmitted signal and the reflected signal returning from the PMT end.
The measured time difference allows the effective signal transmission speed in the cable to be monitored continuously during operation.
The calibrated signal propagation speed for each 20 minute run is incorporated into the event reconstruction to correct the timing information of the air shower detectors.

The second procedure, referred to as the probe calibration, is used to determine the signal size corresponding to a single charged particle.
In this calibration, a probe detector consisting of a plastic scintillator with the size of 25\,cm $\times$ 25\,cm $\times$ 3.5\,cm is placed directly on top of the air shower detector, {and the signal from the probe detector is used as an external trigger.}
The resulting signal distribution provides the reference signal size for one-particle traversal of the detector.
The probe calibration was carried out in June 2023, and the obtained calibration constants are applied to the entire dataset analyzed in this work.
Further details of these calibration procedures are also described in Ref.~\cite{bib:SeiKatoPhD}.

Figure\,\ref{fig:detectorMap} also illustrates the layout of the underground muon detector array planned for the full ALPACA observatory.
The array is designed to consist of four underground water Cherenkov detector units for measurements of the muon component of air showers, enabling $\gamma$/hadron separation and primary mass discrimination.
Further details of the detector design are described in Ref.~\cite{bib:ALPAQUITA}.

The dataset used in this work was collected with the ALPAQUITA surface detector array between June 2023 and June 2024.
The total observation time amounts to $\sim$240 days, corresponding to 5,860 hours, with an overall dead-time fraction of approximately 6.5\%.
After applying the event selection criteria described later, approximately $1\times10^{9}$ events remain and are used for the energy spectrum measurement presented in this work.

\section{Simulation}
\label{sec:sim}

The performance of the ALPAQUITA air shower array is evaluated using a full Monte Carlo simulation.
Air shower events are generated using the CORSIKA simulation package~\citep{bib:CORSIKA}.
The \textsc{EPOS-LHC}~\citep{bib:EPOSLHC} hadronic interaction model is adopted for hadronic interactions above 80\,GeV, while FLUKA~\citep{bib:FLUKA} is used for hadronic interactions below 80\,GeV.
The atmospheric profile used in the nominal CORSIKA simulations is constructed from the Global Data Assimilation System (GDAS)~\cite{bib:GDAS} atmospheric data.
GDAS provides global gridded atmospheric data at 3-hour intervals with a spatial resolution of $1^\circ \times 1^\circ$ in latitude and longitude.
The GDAS data over the data-taking period are averaged, and the resulting profile is used as the nominal atmospheric profile.
The atmospheric pressure obtained from this profile at the observation altitude agrees with the pressure measured at the ALPACA site to within 2\,hPa.
The systematic uncertainty associated with temporal variations in the atmospheric conditions is evaluated from the monthly reconstructed energy spectra, as described in Sec.~\ref{sec:systematic}.

Primary cosmic rays are simulated for five representative nuclear species: proton, helium, nitrogen (representing the CNO group), silicon (representing the Mg--Al--Si group), and iron.
The primary energy is sampled according to a power-law spectrum with a spectral index of $-2.0$ in the energy range from 300\,GeV to 1\,PeV.
The zenith angle of the incoming cosmic rays is distributed isotropically between $0^\circ$ and $50^\circ$.
The core positions of the generated air showers are uniformly distributed within a circular area of 300\,m radius centered on the array.
This area is sufficiently large to fully cover the ALPAQUITA array.

For the nominal simulation set, $1\times10^{8}$ air shower events are generated for each primary species.
To evaluate systematic uncertainties associated with the choice of hadronic interaction model, additional simulation sets are generated using alternative high-energy interaction models such as \textsc{QGSJet\,II-04}~\citep{bib:qgs04}, and \textsc{Sibyll\,2.3e}~\citep{bib:sibyll2.3d}.
For each of these alternative models, $5\times10^{7}$ air showers are generated per primary species.

Secondary particles reaching the observation level are subsequently processed with a detailed detector simulation based on the \textsc{Geant4} framework~\citep{bib:GEANT4}.
The detector response simulation accurately models the scintillators, lead plates, and surrounding materials according to the detector configuration described in Sec.\,\ref{sec:obs}.
The simulated detector signals are processed using the same reconstruction and analysis procedures as applied to the observational data.

\begin{figure}[t]
\centering
\includegraphics[width=\linewidth]{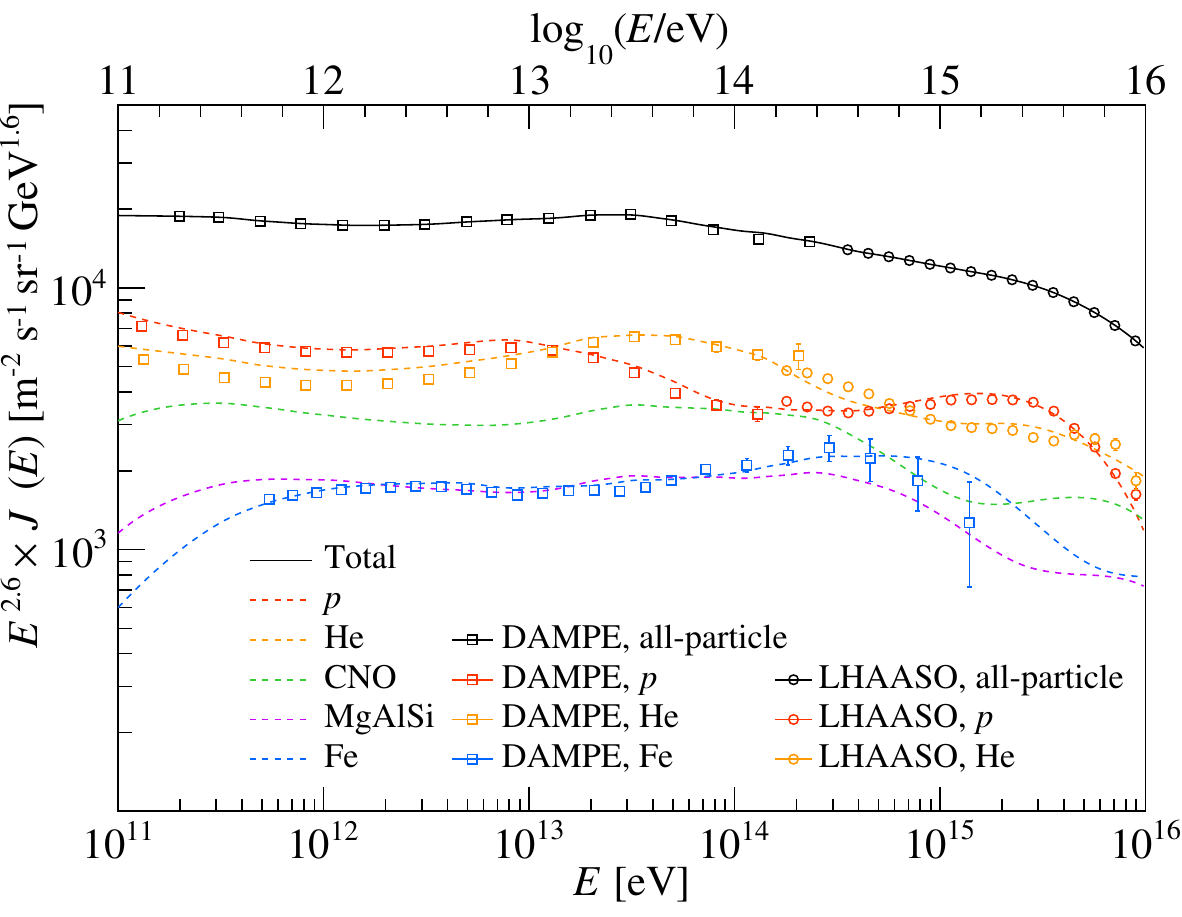}
\caption{\justifying{Predicted cosmic-ray energy spectra based on the modified Recchia--Gabici flux model. {The model predictions are shown by dashed lines for the all-particle spectrum and individual primary components, including proton, helium, CNO, Mg--Al--Si, and iron. The experimental data are shown by markers, with open squares representing direct measurements by DAMPE~\citep{bib:DAMPEall, bib:DAMPE2025} and open circles representing indirect measurements by LHAASO~\citep{bib:LHAASOall, bib:LHAASOproton, bib:LHAASOlight}.}}}
\label{fig:RGmodel}
\end{figure}

The Monte Carlo events are reweighted according to assumed primary cosmic-ray flux {and composition} models.
Three different flux models are considered in this analysis.
The first is the Polygonato model~\citep{Hoerandel:2002yg}, which assumes {a cutoff at a rigidity of 4.5\,PV.}
The second is the H4a model~\citep{Gaisser:2013bla}, which describes Galactic cosmic rays using two components with cutoff rigidities of 120\,TV and 4\,PV.
Both the Polygonato and H4a models were developed primarily to describe the cosmic-ray spectrum in and above the PeV energy region, rather than the detailed spectral structures in the sub-PeV energy range investigated in this work.

The third model is the Recchia--Gabici model, in which Galactic cosmic-ray spectra are described by different transport regimes in the disk and halo, combined with two source populations. The bulk of supernova remnants and a subdominant PeV source component are assumed to have cutoff rigidities of 50\,TV and 5\,PV, respectively~\citep{Recchia:2023mmg}.
This model provides a good description of the individual primary spectra measured by DAMPE up to energies of approximately 100\,TeV~\cite{bib:DAMPE2025}.
At higher energies, however, {this} model does not reproduce the spectral rehardening of the proton spectrum reported by recent measurements by LHAASO and GRAPES-3~\citep{bib:LHAASOproton, bib:GRAPES3}.
To account for the recently observed spectral features, we construct a modified flux model based on the Recchia--Gabici model.
The modification is determined exclusively from external cosmic-ray measurements and does not use the ALPAQUITA data presented in this work.
The all-particle spectrum is adjusted to reproduce the recent DAMPE and LHAASO measurements, while the relative contributions of the individual primary components are modified to reproduce the measured elemental spectra, as shown in Fig.~\ref{fig:RGmodel}.
The resulting all-particle spectrum and elemental fractions are represented by cubic-spline interpolations of tabulated values, from which the flux of each primary component is calculated.
The numerical tables and the implementation used in this analysis are publicly available at Ref.~\citep{bib:zenodo22026669}.
This modified Recchia--Gabici flux model is adopted as the nominal flux model in this work.
The former two models are used to evaluate the systematic uncertainty associated with the assumption of the flux model, and comparisons between the model predictions and the measurements by DAMPE and LHAASO are presented in Appendix\,\ref{app:fluxModel}.

\section{Analysis}
\label{sec:ana}
\subsection{Event Reconstruction and Energy Estimation}
\label{sec:recon}
In this subsection, we describe the event reconstruction procedure, the primary energy estimation, and the event selection applied in the analysis.
Air shower events detected by the ALPAQUITA array are reconstructed through a sequence of procedures to determine the shower core position and arrival direction.
These reconstructed quantities serve as the basis for the subsequent energy estimation.

The core position of each air shower is determined using a density-weighted position defined as
\begin{equation}
(x_c, y_c) = \left( \frac{\sum_i \rho_i^2 x_i}{\sum_i \rho_i^2}, \frac{\sum_i \rho_i^2 y_i}{\sum_i \rho_i^2} \right),
\end{equation}
where $\rho_i$ is the particle density measured at the $i$-th detector, and $(x_i, y_i)$ is the position of that detector {on the ground}.

Using the reconstructed core position, the arrival direction of the shower is determined from the relative timing of detector signals.
The reconstruction assumes a conical shower front with a fixed slope.
The arrival direction vector $\boldsymbol{l}$ and the shower front reference time $t_0$ are obtained by minimizing the following $\chi^2$ function {under the constraint $|\boldsymbol{l}|^2 = 1$}, as follows:
\begin{equation}
\label{eq:chi2}
\chi^2 = \sum_i w_i \left( \boldsymbol{l} \cdot \boldsymbol{x}_i + c(t_i' - t_0) \right)^2,
\end{equation}
where $w_i = \rho_i / \sum_i \rho_i$ is the weight proportional to the particle density, $\boldsymbol{x}_i = (x_i, y_i,z_i)$ is the detector position vector, and $t_i$ is the signal arrival time at the $i$-th detector.
The corrected time $t_i' = t_i - b r_i$ accounts for the conical shape of the shower front, where $r_i$ is the perpendicular distance from the shower axis to the $i$-th detector.
Here, $b$ represents the slope of the shower front cone (see Fig.\,5 in Ref.~\cite{bib:ALPAQUITA} for a schematic illustration), which is fixed to $b = 0.075\,\rm{ns/m}$.

The reconstructed events are required to satisfy several selection criteria to ensure the quality and reliability of the subsequent analysis. 
First, we require that at least two of the three detectors recording the highest particle densities in each event are located inside the dashed boundary shown in Fig.\,\ref{fig:detectorMap}.
This condition suppresses events whose shower cores are located near or outside the edge of the array, where the reconstruction is less reliable.
Second, we require that at least four detectors record particle densities exceeding 1.25 particles.
Third, the number of hit detectors is required to be greater than five.
{Fourth, the minimized value of $\sqrt{\chi^2}$, defined as the square root of Eq.\,\ref{eq:chi2} and expressed in units of length, must be less than 1.0\,m.}
This requirement removes events with poorly reconstructed arrival directions.
Fifth, we require that the reconstructed zenith angle of the event is smaller than $40^\circ$.
Finally, the maximum primary energy of the Monte Carlo simulation is limited to 1\,PeV, whereas the observational data include events with higher energies.
To avoid inconsistencies between the observational data and the simulation, we require $\log_{10}(\Sigma\rho/\rm{m^{-2}}) < 2.8${, corresponding to a primary energy of approximately 600\,TeV according to the energy determination procedure described later in this section.}

\begin{figure}[t]
\centering
\includegraphics[width=\linewidth]{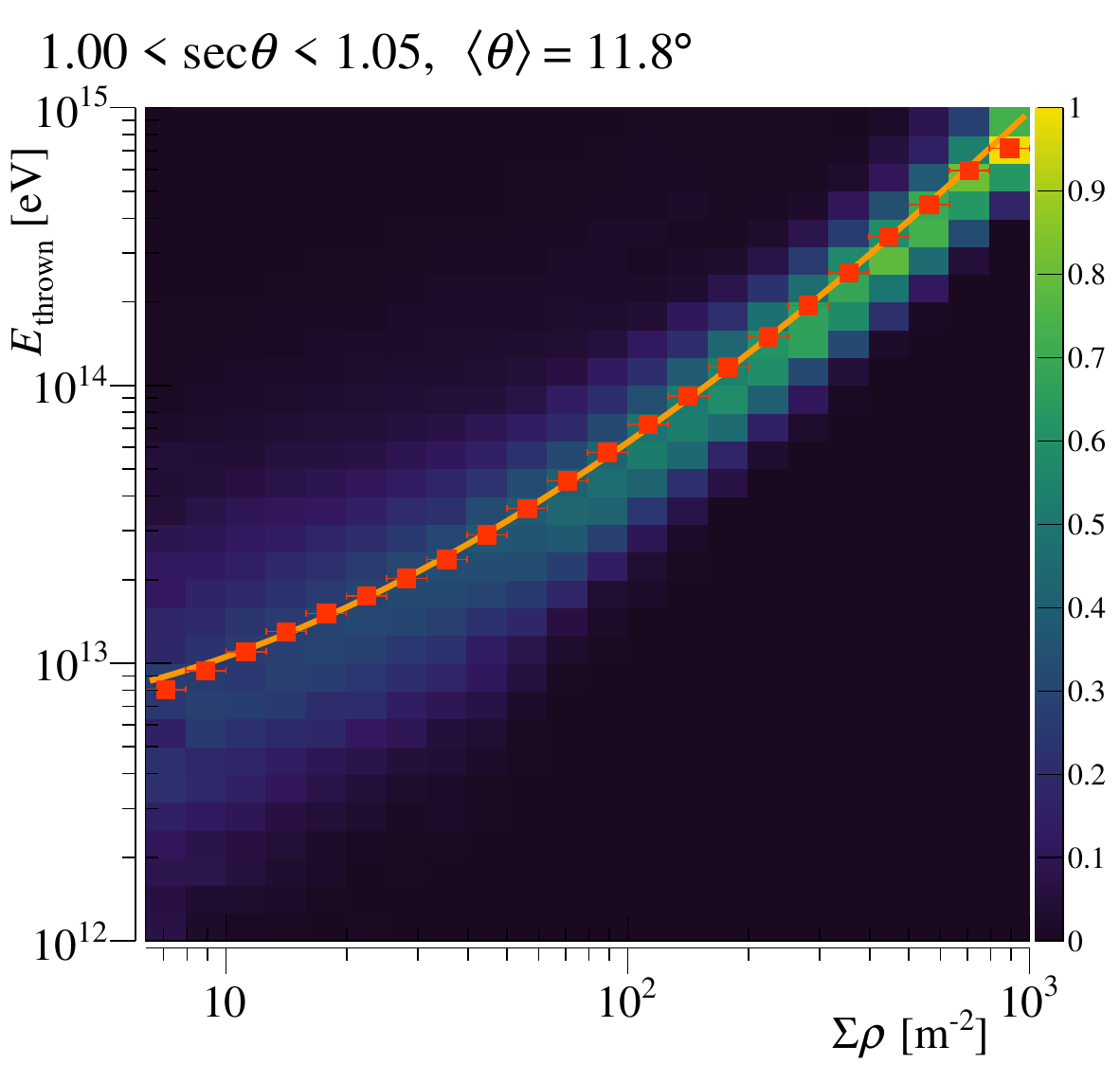}
\caption{\justifying{Correlation between the $\Sigma\rho$ and the primary energy $E_{\mathrm{thrown}}$ for the $\sec\theta$ bin from 1.0 to 1.05.
For visualization purposes, the color scale is normalized independently in each $\Sigma\rho$ bin.
}}
\label{fig:sumRhoVsE}
\end{figure}

After applying these event selection criteria, the primary energy is estimated using the shower size parameter $\Sigma\rho$, defined as the sum of the particle densities over all triggered detectors,
\begin{equation}
\Sigma\rho = \sum_i \rho_i.
\end{equation}
\add{
As described in Sec.\,\ref{sec:obs}, the detector response is approximately linear up to 30 particles per detector.
Signals exceeding this limit are considered saturated and treated as 30 particles in both observational data and Monte Carlo simulations.
These detectors are included in the number of hit detectors and contribute to $\Sigma\rho$ with a particle density of 30 particles.
}
The relation between $\Sigma\rho$ and the primary energy in the CORSIKA simulation, $E_{\mathrm{thrown}}$, is parametrized using a third-order polynomial function.
In deriving this energy conversion, the Monte Carlo events are weighted according to the nominal flux model described in Sec.\,\ref{sec:sim}.
Figure\,\ref{fig:sumRhoVsE} shows an example of the correlation between $\Sigma\rho$ and $E_{\mathrm{thrown}}$ for the $\sec\theta$ bin from 1.0 to 1.05, together with the corresponding third-order polynomial fit.
{Here, $\theta$ denotes the reconstructed zenith angle.}
In the fitting procedure, the mean value of $E_{\mathrm{thrown}}$ is calculated in each $\Sigma\rho$ bin and used as the input to the third-order polynomial fit, as indicated by the red points in the figure.

Because the atmospheric attenuation depends on the zenith angle of the air shower, the observed shower size at a given primary energy varies with $\theta$.
To incorporate this effect, the dataset is divided into bins of $\sec\theta$ from 1.0 to 1.5 with a bin width of 0.05, and the $\Sigma\rho$--$E_{\mathrm{thrown}}$ relation is determined independently in each $\sec\theta$ bin.
Specifically, the mean value of $E_{\mathrm{thrown}}$ is calculated in each $\Sigma\rho$ bin (indicated by the red points in Fig.\,\ref{fig:sumRhoVsE}). For each $\sec\theta$ bin, $E_{\mathrm{thrown}}$ is then parametrized as a function of $\Sigma\rho$ using a third-order polynomial fit to these mean values.

To implement a smooth zenith angle dependence of the energy conversion, each coefficient of the third-order polynomial is further parametrized as a second-order polynomial function of $\sec\theta$.
The resulting parametrization provides a continuous energy conversion as a function of $\Sigma\rho$ and $\sec\theta$, which is applied event by event using the reconstructed zenith angle of each shower.
Thus, the discrete $\sec\theta$ bins are used only to derive the third-order polynomial fit for each zenith-angle interval.
Any residual zenith-angle dependence is evaluated separately as a systematic uncertainty, as described in Sec.~\ref{sec:systematic}.

After applying the above event selection criteria, the performance of the event reconstruction is evaluated using Monte Carlo simulations.
The median energy of the selected events is approximately 6\,TeV.
The core position resolution, defined as the 50\% containment radius of the reconstructed core position relative to the true one, is approximately 15\,m.
Similarly, the angular resolution, defined as the 50\% containment angle between the reconstructed and true arrival directions, is approximately $1^\circ$.

\begin{figure}[t]
\centering
\includegraphics[width=\linewidth]{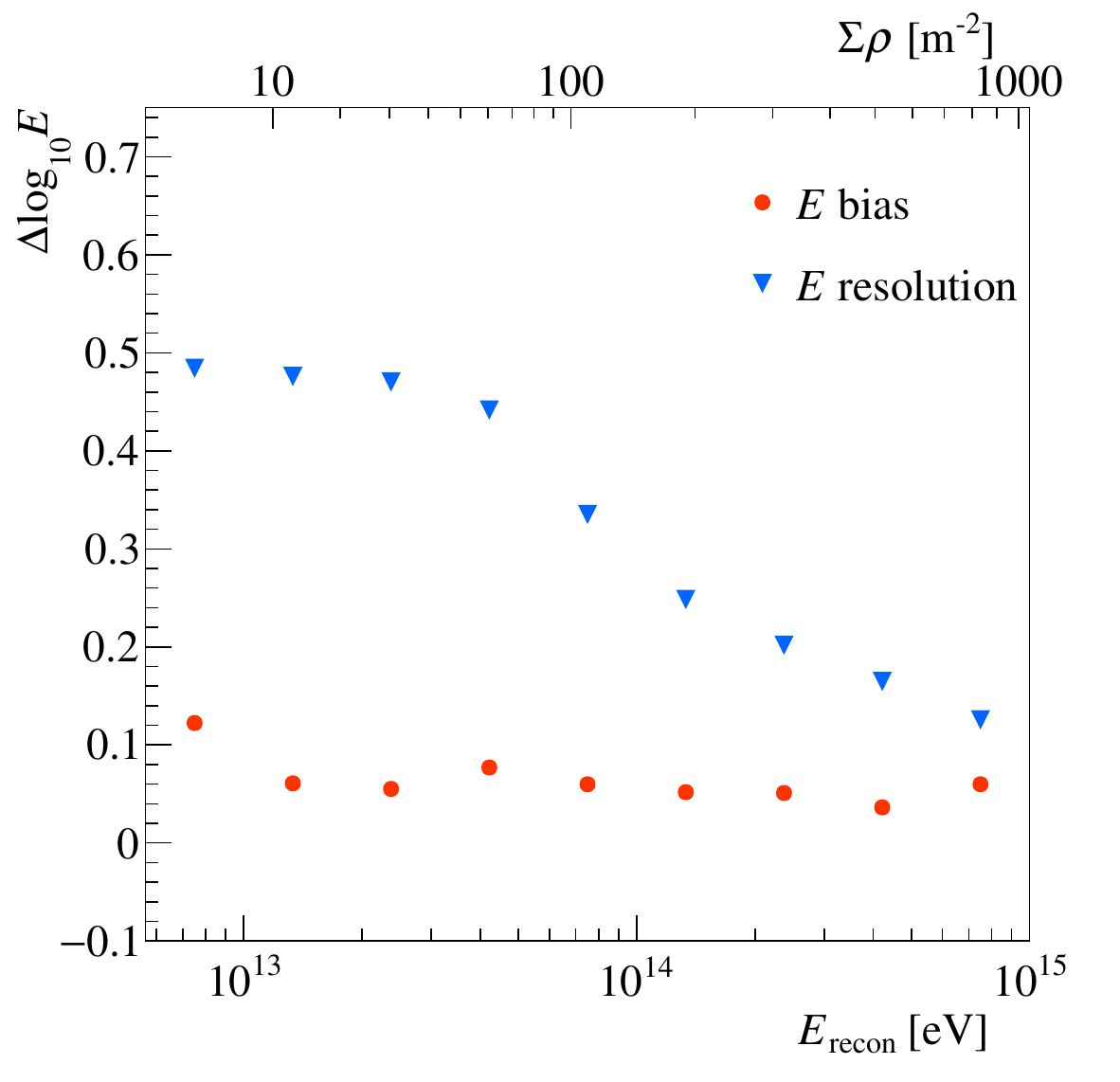}
\caption{\justifying{Energy bias (circles) and resolution (triangles) as a function of reconstructed energy in eV. {The upper axis indicates the corresponding $\Sigma\rho$ values at the zenith angle of $25^\circ$.}}}
\label{fig:energyResolution}
\end{figure}

The performance of the energy reconstruction is further evaluated in terms of the energy bias and energy resolution.
Figure\,\ref{fig:energyResolution} shows the energy bias and resolution as a function of the reconstructed energy.
The energy bias is defined as the mean value of $\Delta \log_{10} E = \log_{10}(E_{\mathrm{recon}}/E_{\mathrm{thrown}})$ in each energy bin, where $E_{\mathrm{recon}}$ is the reconstructed energy derived from the {function of} $\Sigma\rho$ and $\sec\theta$.
The energy resolution is defined as the $1\sigma$ of the $\Delta \log_{10} E$ distribution.
As shown in Fig.\,\ref{fig:energyResolution}, the energy bias is small over the analyzed energy range, while the energy resolution improves with increasing energy.
At energies around $10^{13}$\,eV, the resolution is $\Delta \log_{10} E = 0.48$, and it gradually improves to about $\Delta \log_{10} E = 0.1$ toward $10^{15}$\,eV.
Although a small positive energy bias remains, its effect is corrected through the unfolding procedure described in Sec.\,\ref{sec:acceptance}, which accounts for bin-to-bin migrations using the detector response matrix derived from Monte Carlo simulations.

\begin{figure*}
\begin{subfigure}{\textwidth}
\vspace{-2.5mm}
\begin{minipage}[l]{0.495\hsize}
\includegraphics[width=0.95\linewidth]{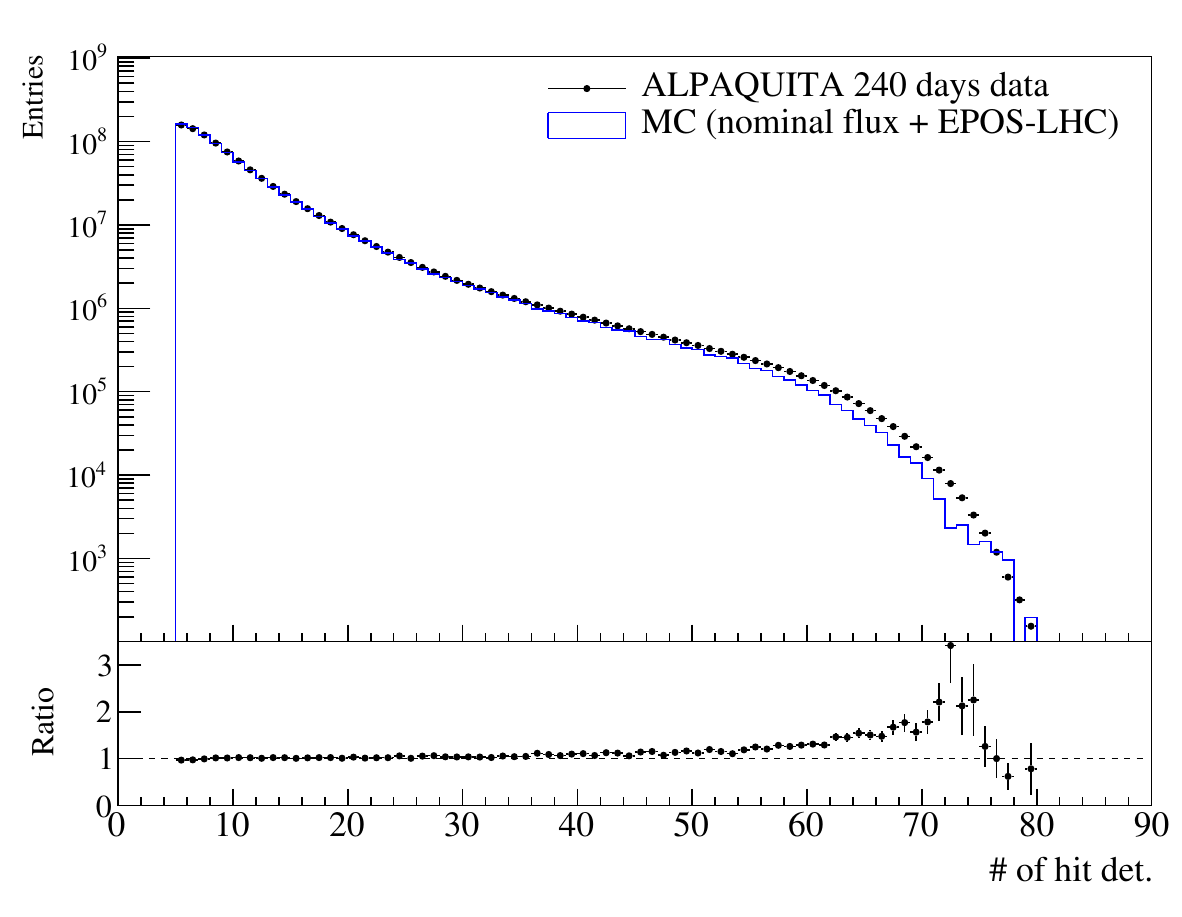}
\vspace{-4mm}
\subcaption{Number of hit detectors}
\label{fig:dataMCcomparisonA}
\end{minipage}
\hfill
\begin{minipage}[r]{0.495\hsize}
\includegraphics[width=0.95\linewidth]{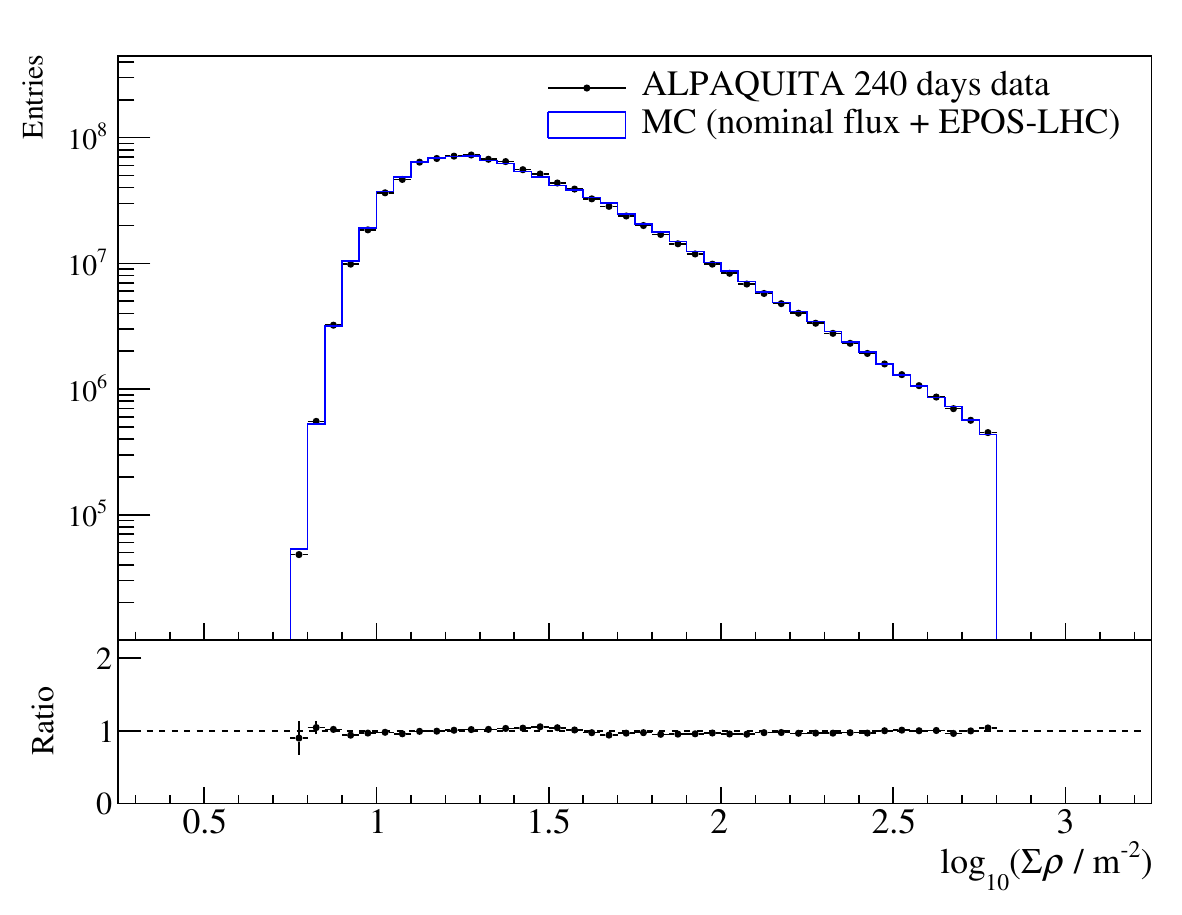}
\vspace{-4mm}
\subcaption{$\Sigma\rho$}
\label{fig:dataMCcomparisonB}
\end{minipage}
\end{subfigure}
\begin{subfigure}{\textwidth}
\vspace{-1mm}
\begin{minipage}[l]{0.495\hsize}
\includegraphics[width=0.95\linewidth]{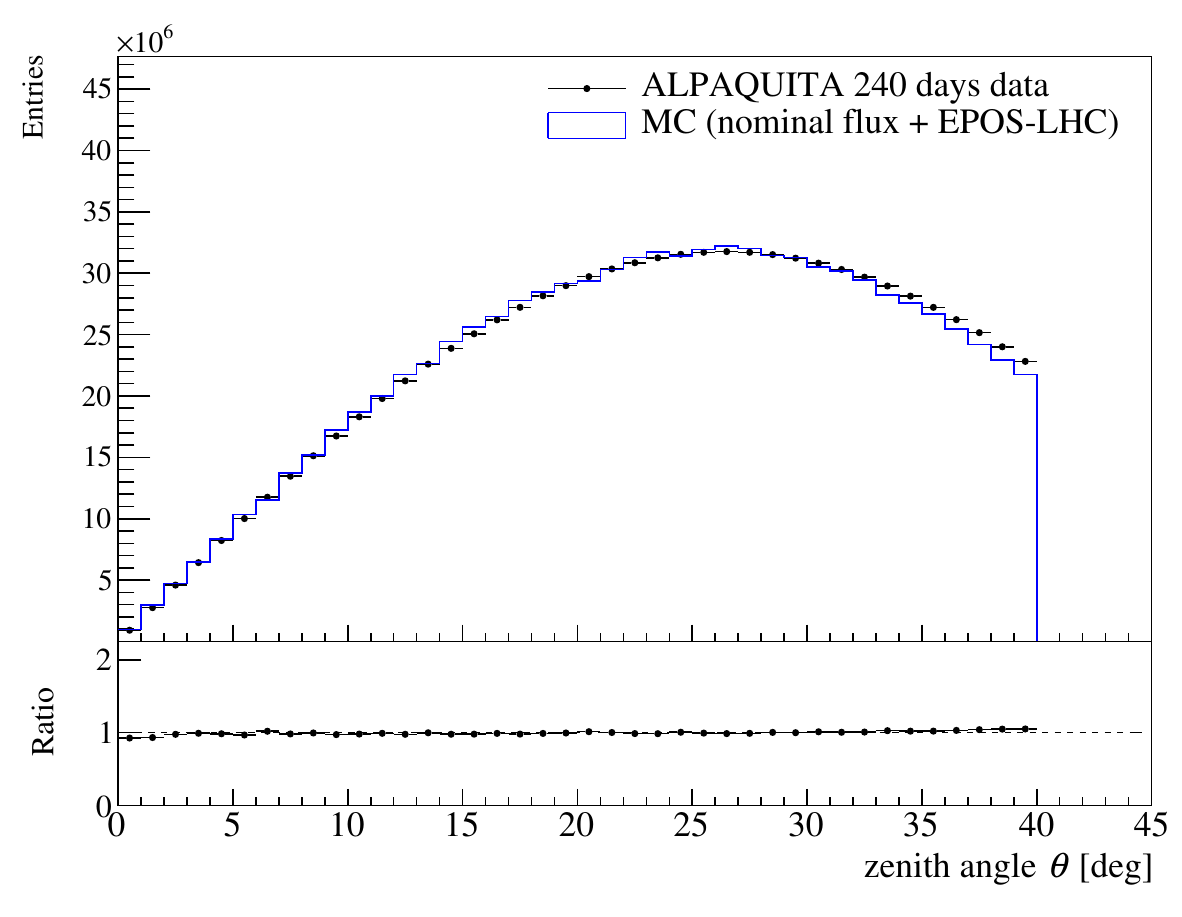}
\vspace{-4mm}
\subcaption{zenith angle $\theta$}
\label{fig:dataMCcomparisonC}
\end{minipage}
\hfill
\begin{minipage}[r]{0.495\hsize}
\includegraphics[width=0.95\linewidth]{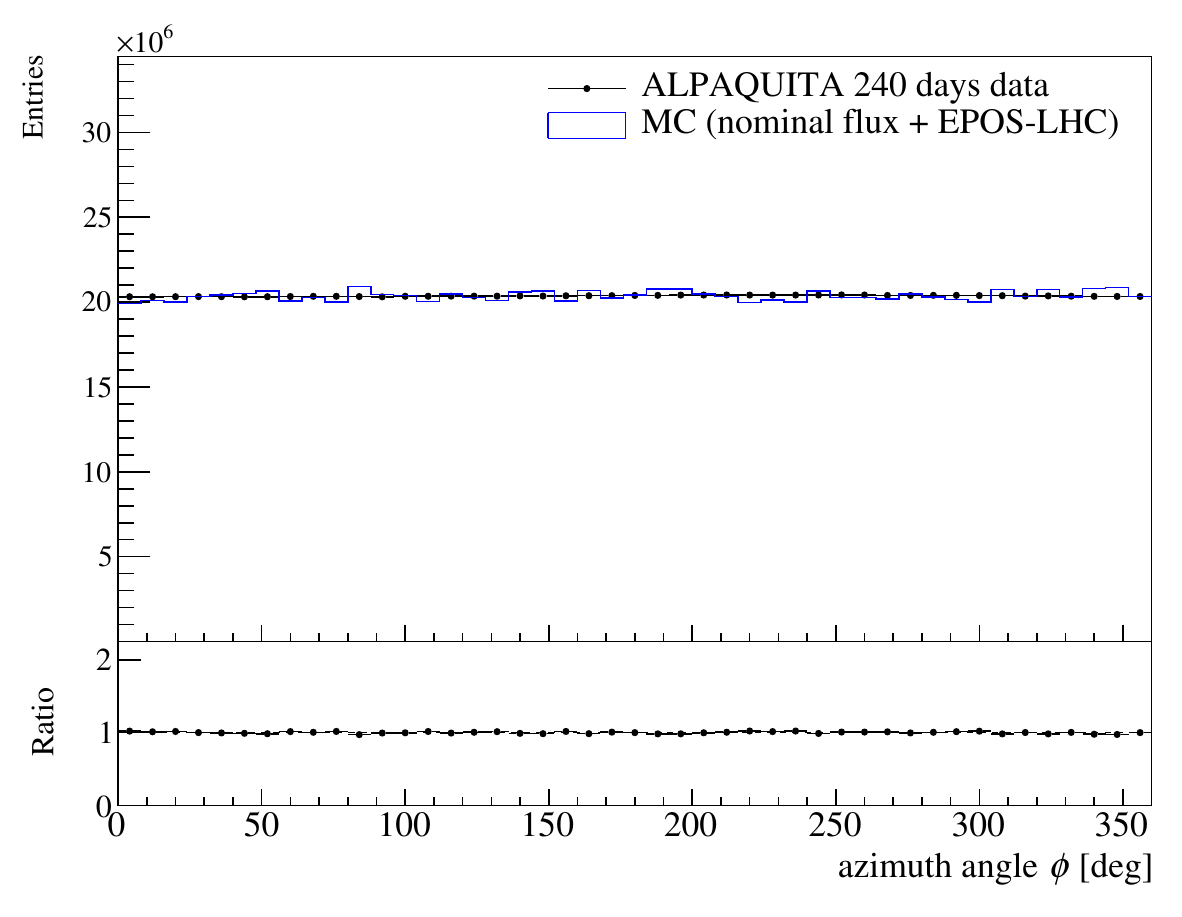}
\vspace{-4mm}
\subcaption{azimuth angle $\phi$}
\label{fig:dataMCcomparisonD}
\end{minipage}
\end{subfigure}
\begin{subfigure}{\textwidth}
\vspace{-1mm}
\begin{minipage}[l]{0.495\hsize}
\includegraphics[width=0.95\linewidth]{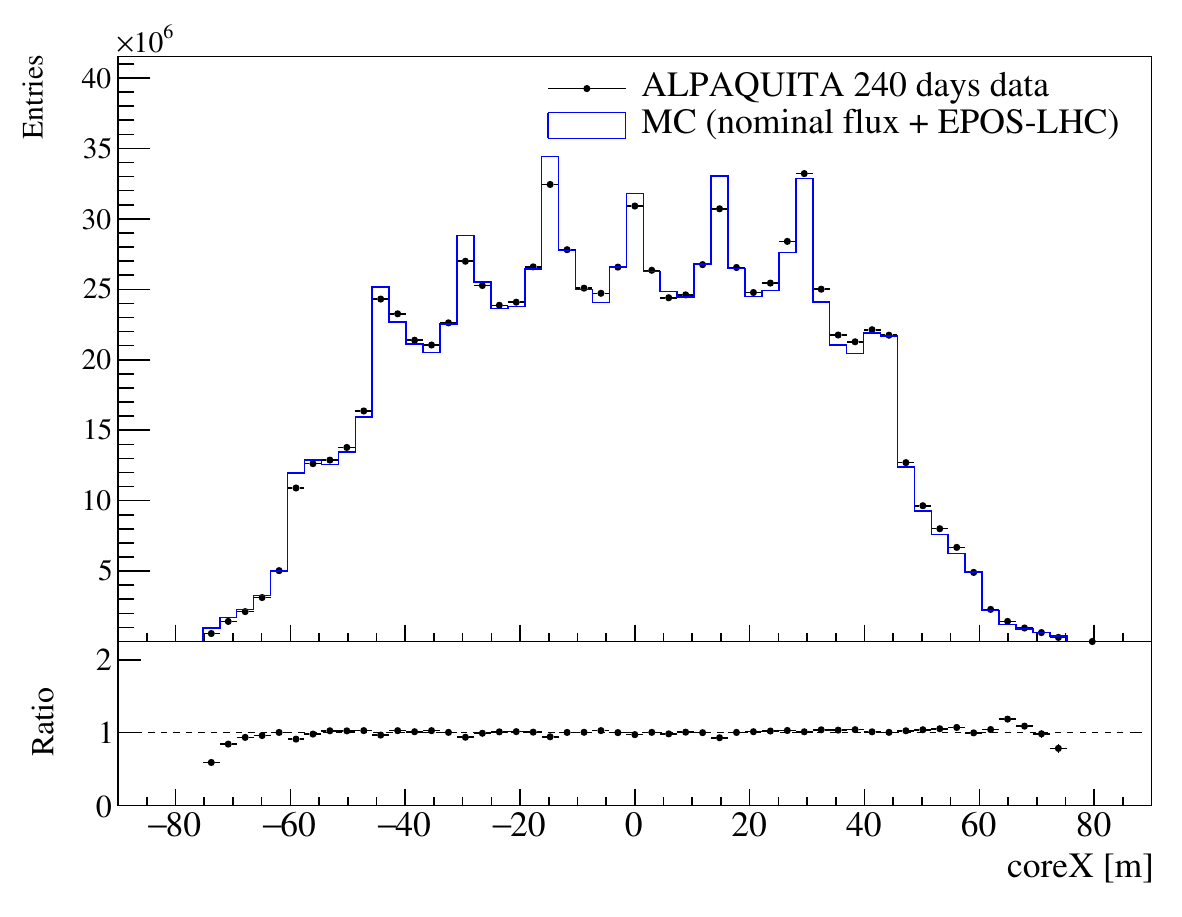}
\vspace{-4mm}
\subcaption{Core position in $x$}
\label{fig:dataMCcomparisonE}
\end{minipage}
\hfill
\begin{minipage}[r]{0.495\hsize}
\includegraphics[width=0.95\linewidth]{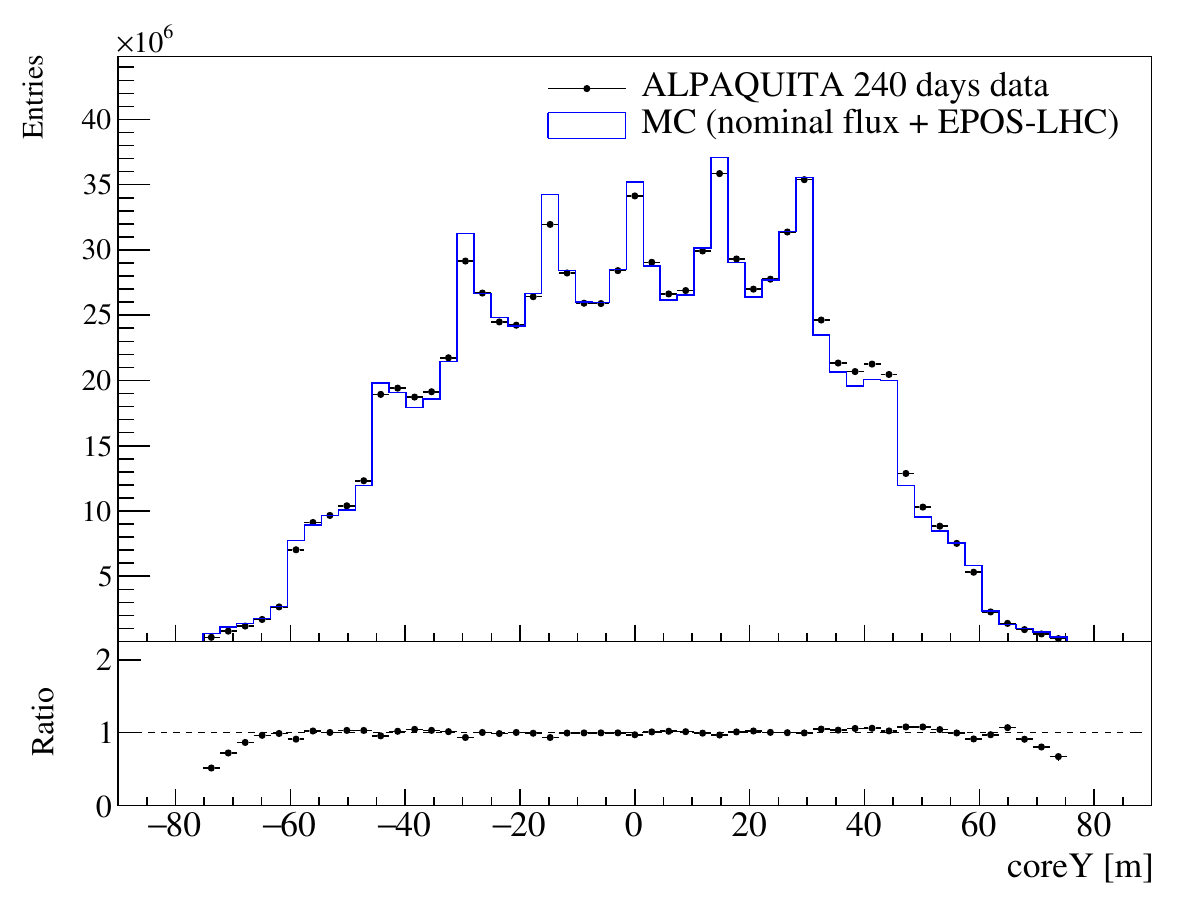}
\vspace{-4mm}
\subcaption{Core position in $y$}
\label{fig:dataMCcomparisonF}
\end{minipage}
\end{subfigure}
\caption{\justifying{Comparison between observational data and Monte Carlo simulations after event selection. The distributions of (a) number of hit detectors, (b) energy estimator $\Sigma\rho$, (c) zenith angle, (d) azimuth angle, and reconstructed shower core positions in (e) $x$ and (f) $y$ are shown.
The lower panels show the ratio of data to Monte Carlo.}}
\label{fig:dataMCcomparison}
\end{figure*}

\subsection{Data and Monte Carlo Comparisons}
\label{sec:datamc}

To validate the detector simulation and the analysis procedure, a detailed comparison between observational data and Monte Carlo simulations is performed for several key reconstructed observables.
Figure\,\ref{fig:dataMCcomparison} shows the comparison of distributions after applying the event selection criteria described in Sec.\,\ref{sec:recon}.
In these comparisons, the Monte Carlo distributions are normalized to the total number of events in the observational data.
Figures\,\ref{fig:dataMCcomparisonA} and \ref{fig:dataMCcomparisonB} present the distributions of the number of hit detectors and the energy estimator $\Sigma\rho$, respectively.
Figures\,\ref{fig:dataMCcomparisonC} and \ref{fig:dataMCcomparisonD} show the reconstructed zenith and azimuth angle distributions.
Figures\,\ref{fig:dataMCcomparisonE} and \ref{fig:dataMCcomparisonF} present the reconstructed shower core position distributions in the {E-W direction} ($x$) and {N-S direction} ($y$) directions.
The characteristic steplike structures arise from the discrete detector layout and are consistently reproduced by the simulation.

As the Monte Carlo predictions are model-dependent, we do not expect exact agreement in these distributions.
Nevertheless, overall, good agreement is observed between the observational data and the Monte Carlo simulation except for the number of hit detectors.
For the number of hit detectors (Fig.\,\ref{fig:dataMCcomparisonA}), the overall trend of the distribution is consistent between the observational data and the Monte Carlo simulation.
However, a visible deviation is observed in the region with a large number of hit detectors, approximately above 50 counters.

The origin of this deviation cannot be uniquely identified.  
It may arise from residual uncertainties in the assumed primary flux model, which, although chosen to be the most realistic description currently available, does not provide a perfect representation of the true cosmic-ray flux.
Additional contributions may originate from limitations in the air shower simulation itself, including the modeling of hadronic interactions and shower development, as well as from the uncertainty in the absolute energy scale of the detector.
Although several possible sources can be considered, it is difficult to identify the origin of this deviation conclusively.

It is important to note, however, that the events in the region with more than 50 hit detectors constitute less than $1\%$ of the total selected dataset, with a mean reconstructed energy of approximately $10^{14.5}$\,eV.
Therefore, the impact of this discrepancy on the overall spectrum measurement is expected to be limited.
Nevertheless, the possible effect associated with this deviation is conservatively taken into account in the evaluation of the systematic uncertainties.

On the other hand, for the energy estimator, $\Sigma\rho$, an excellent agreement between data and simulation is observed over the full range.
This indicates that the energy reconstruction is robust against the above-mentioned discrepancy in the hit-detector multiplicity distribution.

Taken together, these comparisons indicate that, within the precision required for the present analysis, the Monte Carlo simulation provides a reliable description of the detector response and the event reconstruction performance.
It can therefore be used for the calculation of the detector acceptance and for constructing the response matrix used in the unfolding procedure presented in the following sections.

\section{Results}
\label{sec:res}

\subsection{Acceptance and Unfolding}
\label{sec:acceptance}

The differential all-particle cosmic-ray flux is expressed as
\begin{equation}
J(E) = \frac{N(E)}{T \, A(E) \, \Delta E},
\label{eq:CRflux}
\end{equation}
where $N(E)$ is the number of events in a given energy bin, $T = 1.973\times10^{7}$\,s is the effective observation time after accounting for the 6.5\% dead-time fraction, $A(E)$ is the detector acceptance, and $\Delta E$ is the width of the energy bin.

In this analysis, the detector acceptance is evaluated using Monte Carlo simulations.
For a given true energy bin $E_{\mathrm{thrown}}$, the acceptance is calculated as
\begin{equation}
A(E) =
A\Omega\sum_{\mathrm{el}} f^{\mathrm{el}}(E_{\mathrm{thrown}})
\,
\frac{N_{\mathrm{sel}}^{\mathrm{el}}(E_{\mathrm{thrown}})}{N_{\mathrm{gen}}^{\mathrm{el}}(E_{\mathrm{thrown}})},
\end{equation}
where the summation runs over the primary cosmic-ray elements considered in the simulation.
In this work, five representative primary species are used, as described in Sec.\,\ref{sec:sim}.
Here, $f^{\mathrm{el}}(E_{\mathrm{thrown}})$ denotes the fractional contribution of each primary species to the total cosmic-ray flux at the given energy.
These fractions are taken from the nominal flux model adopted in this analysis.
The quantities $N_{\mathrm{gen}}^{\mathrm{el}}(E_{\mathrm{thrown}})$ and $N_{\mathrm{sel}}^{\mathrm{el}}(E_{\mathrm{thrown}})$ represent the numbers of generated and selected Monte Carlo events with thrown energy $E_{\mathrm{thrown}}$, respectively, after applying the same event selection criteria as used for the observational data.

\begin{figure}[t]
\centering
\includegraphics[width=\linewidth]{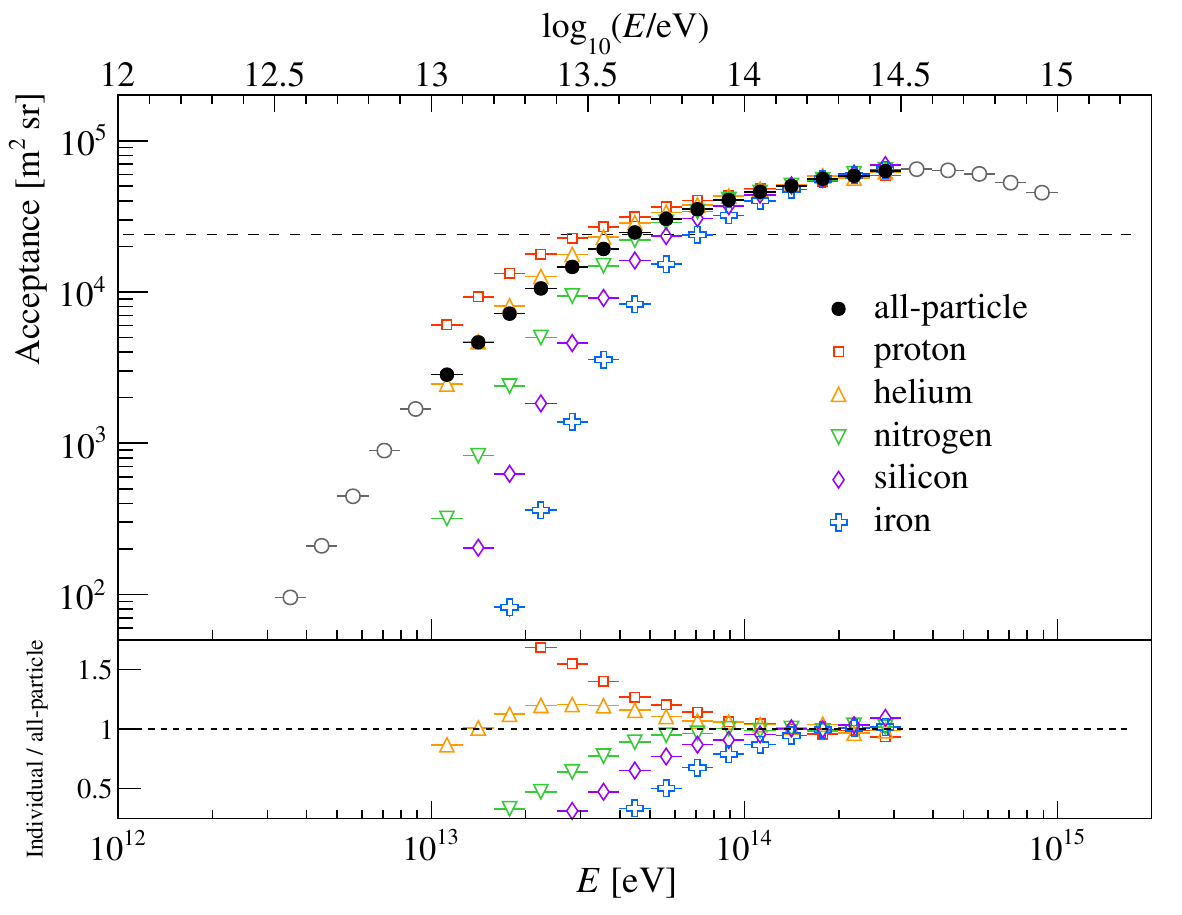}
\caption{\justifying{Detector acceptance as a function of the thrown primary energy, evaluated using Monte Carlo simulations. The filled black circles represent the data points within the energy range used to derive the final energy spectrum, while the open gray circles indicate those outside this range. \add{The colored open symbols represent the acceptances obtained assuming pure compositions of proton, helium, nitrogen, silicon, and iron primaries. The lower panel shows the ratio of the acceptance for each individual primary to the all-particle acceptance.} The horizontal dashed line indicates the reference acceptance \(A_{\rm arr}\pi\sin^2 40^\circ\).
Here, \(A_{\rm arr}=18,450\,\mathrm{m}^2\) denotes the physical area covered by the ALPAQUITA air shower array. This value corresponds to the expected acceptance for the array area and the zenith angle range used in the analysis.}}
\label{fig:acceptance}
\end{figure}

The geometrical acceptance $A\Omega$ is determined by the Monte Carlo generation conditions.
Air showers are generated with core positions uniformly distributed within a circular area of radius $R = 300$\,m and with zenith angles uniformly distributed between $0^\circ$ and $50^\circ$.
Accordingly, the geometrical acceptance is given by
\begin{equation}
\begin{aligned}
A\Omega
&=
\pi R^2
\int_{0}^{2\pi} d\phi
\int_{0}^{\theta_{\max}} \sin\theta \cos\theta \, d\theta \\
&=
\pi R^2 \, \pi \sin^2 \theta_{\max},
\end{aligned}
\end{equation}
where $\theta_{\max} = 50^\circ$.

Figure\,\ref{fig:acceptance} shows the resulting detector acceptance as a function of the thrown primary energy.
The acceptance increases with energy as the trigger and reconstruction efficiencies improve, except at energies above $10^{14.5}$\,eV, which reflects the effect of the upper shower-size selection $\log_{10}(\Sigma\rho/\rm{m^{-2}}) < 2.8$ introduced in Sec.\,\ref{sec:recon}.

\begin{figure}[t]
\centering
\includegraphics[width=\linewidth]{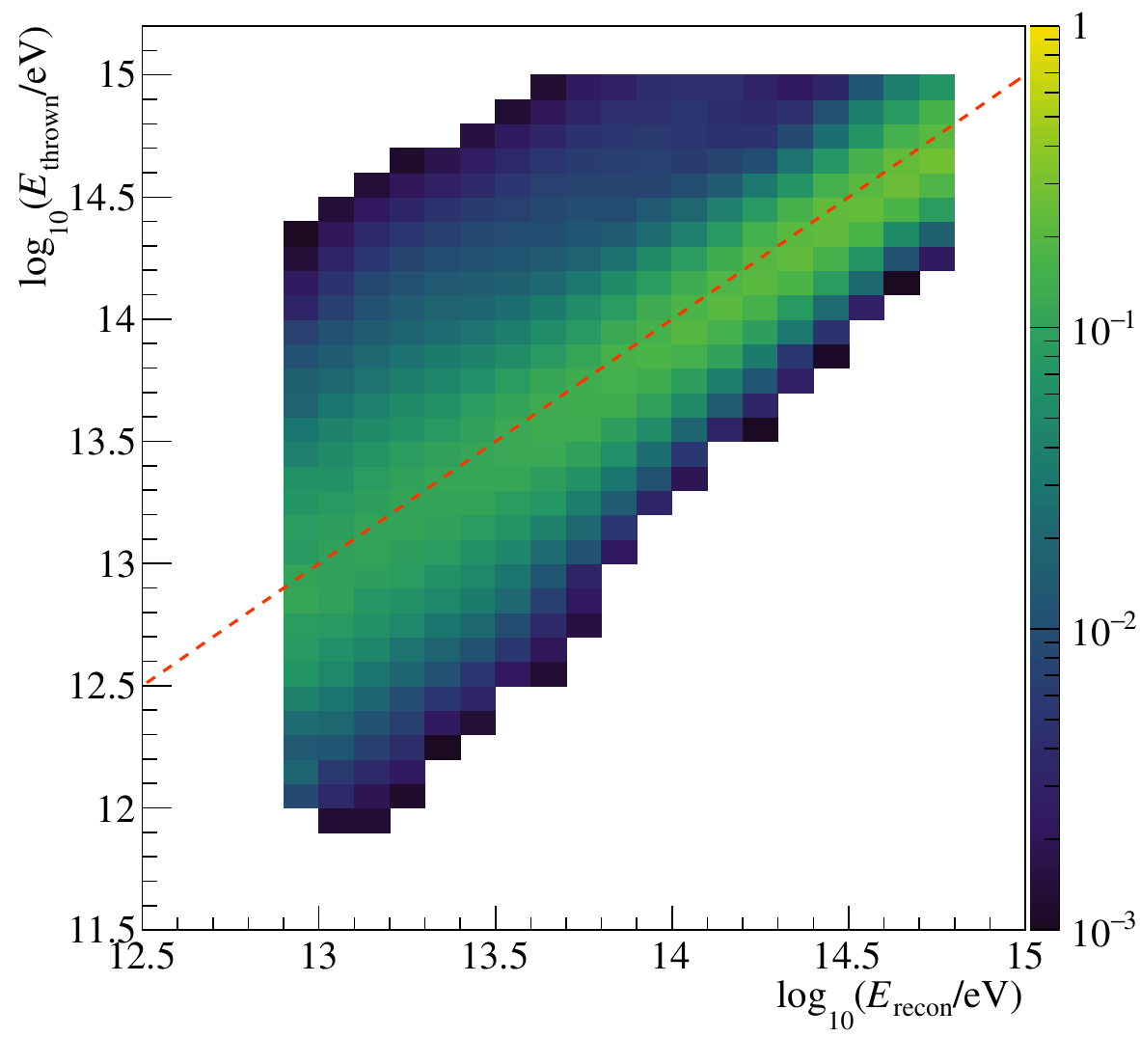}
\caption{\justifying{Response matrix used for the unfolding procedure. The color scale represents the  probability $P(E_{\mathrm{thrown}}\mid\,E_{\mathrm{recon}})$. The red-dashed line represents the $E_{\mathrm{thrown}}$ = $E_{\mathrm{recon}}$ case.}}
\label{fig:unfoldMatrix}
\end{figure}

Because of the residual energy bias and the finite energy resolution of the detector, the reconstructed energy distribution does not exactly correspond to the true primary energy distribution.
As a result, the observed event distribution $N(E)$ in Eq\,\ref{eq:CRflux} is distorted by bin-to-bin migrations caused by the detector response.
To recover the true energy distribution $N(E_{\mathrm{thrown}})$ from the reconstructed energy distribution $N(E_{\mathrm{recon}})$, an unfolding procedure is required.

{In this analysis, we perform the unfolding using} the Bayesian iterative method proposed by Ref.~\cite{bib:DAgostini}.
This method corrects for the residual energy bias and the finite energy resolution of the detector, both of which cause event migrations between reconstructed energy bins depending on the spectral shape.
The correction is performed using the response matrix, which represents the probability $P(E_{\mathrm{thrown}} \mid E_{\mathrm{recon}})$ of a true primary energy $E_{\mathrm{thrown}}$ given a reconstructed energy $E_{\mathrm{recon}}$.
Figure\,\ref{fig:unfoldMatrix} shows the response matrix used in this analysis, derived from the Monte Carlo simulation.

Starting from an initial prior distribution, the method iteratively updates the estimated true energy spectrum using Bayes’ theorem.
In this analysis, the unfolding is performed using four iterations, corresponding to the default setting of the $\texttt{RooUnfoldBayes}$ algorithm implemented in $\textsc{Root}$~\citep{bib:ROOT}.
The choice of the iteration number and its impact on the unfolded spectrum are discussed later as a source of systematic uncertainty.

\begin{figure}[t]
\centering
\includegraphics[width=\linewidth]{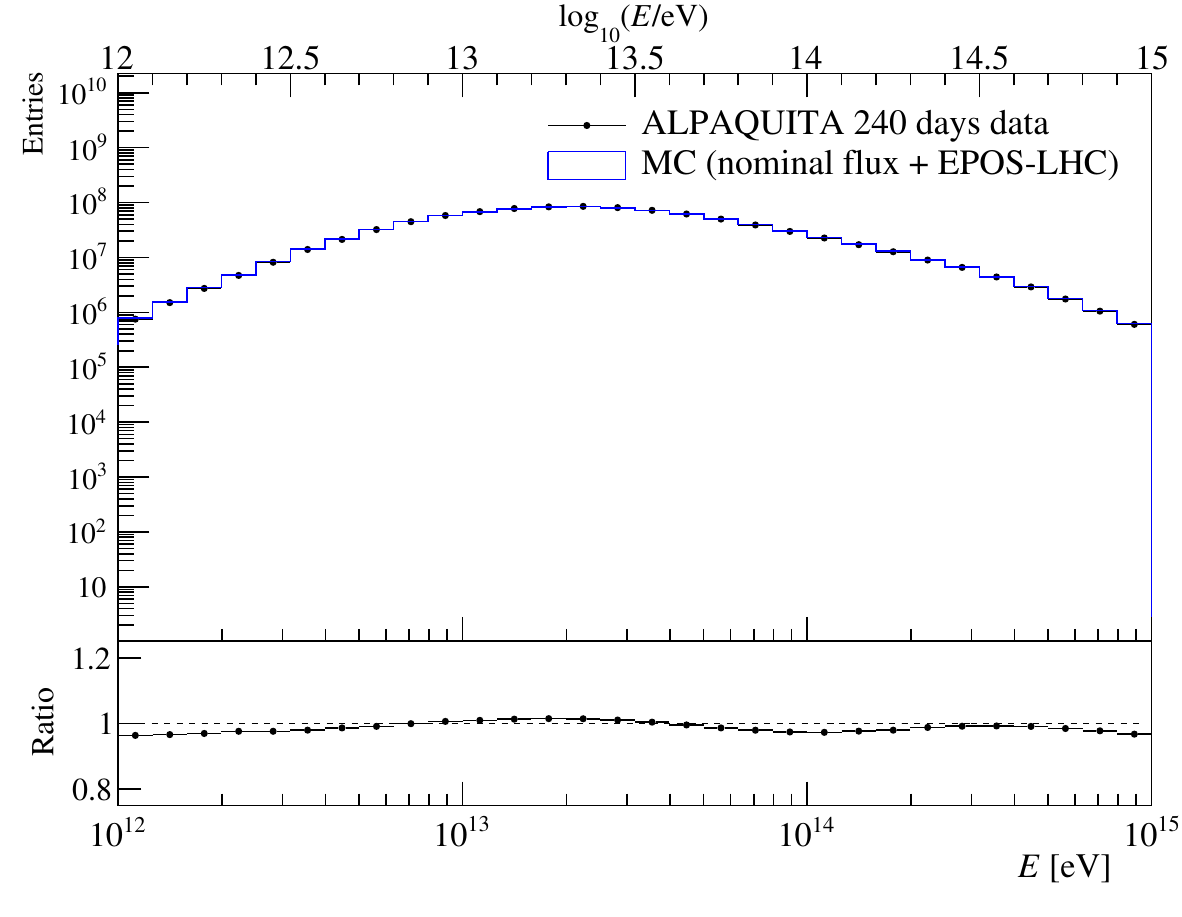}
\caption{\justifying{Comparison of the unfolded energy distributions between observational data and Monte Carlo simulation. The upper panel shows the unfolded energy distributions as a function of the true energy $E$, while the lower panel presents the ratio of data to Monte Carlo.}}
\label{fig:unfoldEdist}
\end{figure}

Figure\,\ref{fig:unfoldEdist} shows the unfolded energy distributions obtained from the observational data and the Monte Carlo simulation.
Both distributions are unfolded using the same response matrix and the same unfolding procedure described above.
Overall, good agreement is observed between the data and Monte Carlo distributions over the analyzed energy range, indicating that the detector response and unfolding procedure provide a reasonable description of the observed data.
At the same time, a localized deviation between the unfolded data and Monte Carlo distributions is visible around 100\,TeV.
This deviation and its possible implications are discussed in the following sections.

\begin{figure*}[t]
\centering
\includegraphics[width=\linewidth]{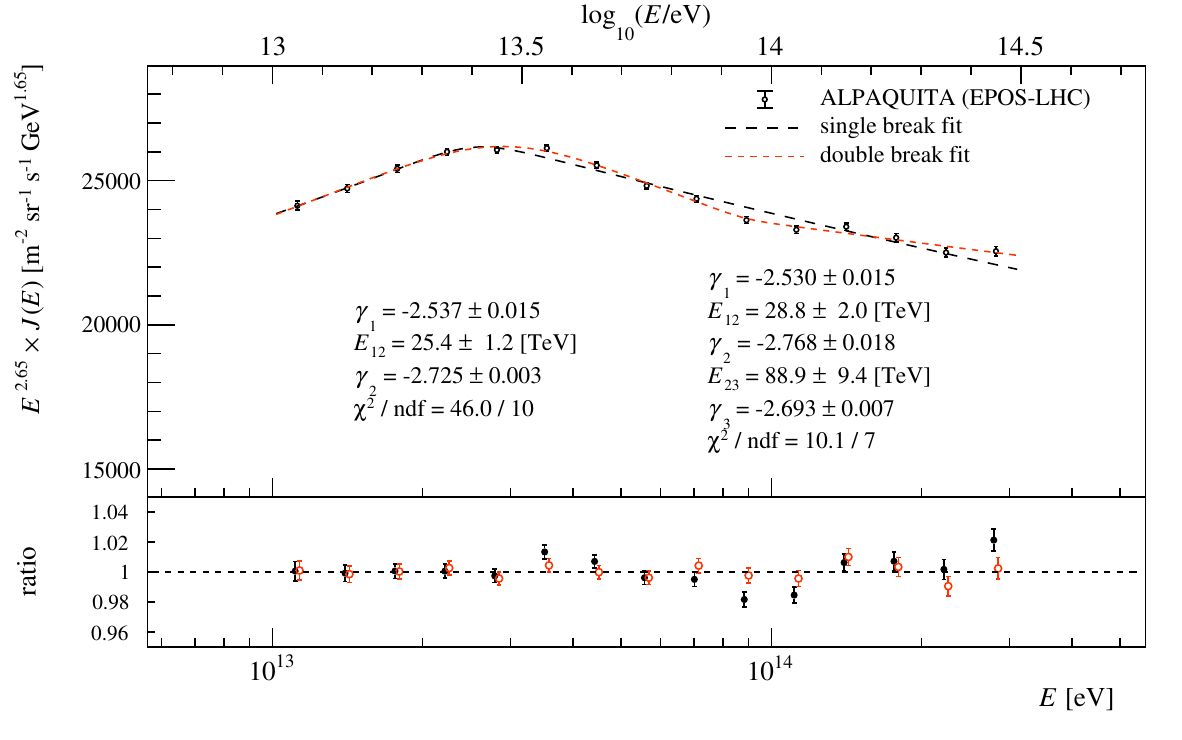}
\vspace{-5mm}
\caption{\justifying{All-particle cosmic-ray energy spectrum measured by this work. \add{The spectrum was obtained using the nominal flux model described in Sec.\,\ref{sec:sim}}. The spectrum is shown as $E^{2.65} J(E)$ as a function of the primary energy. The error bars represent the total statistical uncertainties. The dashed and dotted curves indicate the results of spectral fits using broken power-law models, and the corresponding best-fit parameters are shown in the figure. The lower panels show the ratio between the measured spectrum and the fitted curves.}}
\label{fig:spectrumE27wFit}
\end{figure*}

\subsection{Energy Spectrum}
\label{sec:spectrum}
The all-particle cosmic-ray energy spectrum is derived according to Eq.\,\ref{eq:CRflux}, using the unfolded energy distribution, the detector acceptance, and the total observation time, all of which have been evaluated as described in the preceding sections.

As shown in Fig.\,\ref{fig:unfoldEdist}, the number of events in each energy bin is of the order of $10^{7}$.
As a result, the purely statistical uncertainty originating from the observational data is sufficiently small and negligible.

On the other hand, the Monte Carlo statistics used in the unfolding procedure are limited compared to those of the observational data.
This introduces an additional statistical uncertainty associated with the unfolding process itself.
The corresponding statistical uncertainty, denoted as $\sigma_{\mathrm{stat}}^{\rm MC}$, is evaluated following the procedure described by the author of Ref.~\cite{Adye:2011}.
The statistical uncertainty from the Monte Carlo simulation is added in quadrature to that of the observational data to obtain the total statistical uncertainty.

Figure\,\ref{fig:spectrumE27wFit} shows the measured all-particle cosmic-ray energy spectrum obtained with the ALPAQUITA array.
{The numerical values of the measured flux are summarized in Table\,\ref{table:datapoint}.}
To emphasize spectral structures, the flux is multiplied by $E^{2.65}$. 
The resulting spectrum clearly exhibits deviations from a single power-law behavior over the analyzed energy range.

To quantify these spectral features, the spectrum is fitted using power-law functions with smooth breaks.
Both single-break and double-break scenarios are considered.
The fitting function is defined as
\begin{equation}
    J(E) = J_0 \left( \frac{E}{E_0} \right)^{\gamma_1} 
    \prod_{i=1}^{1\,\rm{or}\,2} \left[ 1 + \left( \frac{E}{E_{ij}} \right)^{\frac{1}{\omega_{ij}}} \right]^{(\gamma_j - \gamma_i) \omega_{ij}},
    \label{eq:spectrumFitFunction}
\end{equation}
with $j = i + 1$.
Here, $J_0$ is the normalization constant, and the reference energy is fixed to $E_0 = 10^{13}$\,eV.
The parameter $\gamma_1$ represents the spectral index below the first break energy.
The parameters $E_{12}$ and $E_{23}$ denote the break energies between $\gamma_1$ and $\gamma_2$, and between $\gamma_2$ and $\gamma_3$, respectively.

The smoothness of the spectral breaks is parameterized by $\omega_{12}$ and $\omega_{23}$.
In these fits, their minimum values are fixed to $\omega_{ij} = 0.05$, which corresponds to the smallest break width that can be reliably resolved given the size of the energy intervals.

\begin{table}[t]
\centering
\caption{\justifying{Best-fit parameters for the spectrum fits in Fig.\,\ref{fig:spectrumE27wFit}. Uncertainties are statistical only.}}
\label{tab:spectrumFitParams}
\begin{tabular}{lcc}
\hline
\hline
Parameter & Single break & Double breaks \\
\hline
$J_{0}$ & $(5.980 \pm 0.041)\times 10^{-7}$ & $(5.974 \pm 0.046)\times 10^{-7}$ \\
$\gamma_{1}$ & $-2.537 \pm 0.015$ & $-2.530 \pm 0.015$ \\
$E_{12}$ [TeV] & $25.4 \pm  1.2$ & $28.8 \pm  2.0$ \\
$\gamma_{2}$ & $-2.725 \pm 0.003$ & $-2.768 \pm 0.018$ \\
$\omega_{12}$ & $0.084 \pm 0.039$ & $0.188 \pm 0.077$ \\
$E_{23}$ [TeV] & --- & $88.9 \pm  9.4$ \\
$\gamma_{3}$ & --- & $-2.693 \pm 0.007$ \\
$\omega_{23}$ & --- & $0.050 \pm 0.102$ \\
$\chi^{2}/\mathrm{ndf}$ & $46.0/10$ & $10.1/7$ \\
\hline
\hline
\multicolumn{3}{l}{\rule{0pt}{3ex}$^{\dagger}$ In units of $\mathrm{m}^{-2}\,\mathrm{s}^{-1}\,\mathrm{sr}^{-1}\,\mathrm{GeV}^{-1}$.} \\
\end{tabular}
\end{table}

The best-fit parameters obtained from these fits are summarized in Table.\,\ref{tab:spectrumFitParams}.
For the single-break fit, a clear softening of the spectrum is observed at $E_{12} = 25.4 \pm 1.2$\,TeV, where the spectral index changes from $\gamma_{1} = -2.537 \pm 0.015$ to $\gamma_{2} = -2.725 \pm 0.003$.
However, the goodness-of-fit is relatively poor, with $\chi^{2}/\mathrm{ndf} = 46.0/10$, indicating that a single spectral break does not fully describe the structure of the measured spectrum.

In contrast, the double-break fit provides a significantly improved description of the data.
In this scenario, the spectrum exhibits a softening around $E_{12} = 28.8 \pm 2.0$\,TeV, followed by a hardening at $E_{23} = 88.9 \pm 9.4$\,TeV.
The corresponding change in the spectral indices is from $\gamma_{1} = -2.530 \pm 0.015$ to $\gamma_{2} = -2.768 \pm 0.018$, and subsequently to $\gamma_{3} = -2.693 \pm 0.007$.
The substantially smaller value of $\chi^{2}/\mathrm{ndf} = 10.1/7$ demonstrates that the double-break model provides a much better representation of the observed spectrum.


{
As a cross-check of the dependence on the fitting function, we also performed fits using piecewise broken power-law functions, in which the spectral index changes discontinuously at the break energies and no smoothness parameters are introduced.
The details of the fitting functions and the fit results are presented in Appendix~\ref{app:piecewiseFit}.
The break energies obtained with the piecewise double-break fit, $E_{12}=31.2\pm1.0\,\mathrm{TeV}$ and $E_{23}=90.0\pm10.1\,\mathrm{TeV}$, are statistically consistent with those obtained using Eq.\,\ref{eq:spectrumFitFunction}.
This result indicates that the two-break structure obtained from the fit is not an artifact of the smoothness parameters introduced in Eq.\,\ref{eq:spectrumFitFunction}.
}

The first break around 30\,TeV corresponds to the spectral feature that has been reported by previous direct and indirect measurements, as discussed in Sec.\,\ref{sec:intro}.
As discussed below, this feature remains present when alternative primary flux models are used in the simulation and unfolding, indicating that it is not introduced solely by the assumed input spectrum.

In addition, the double-break fit suggests a second spectral feature at $\sim 90$\,TeV, corresponding to a spectral index change of $\Delta\gamma \sim 0.1$.
To our knowledge, such a second break in the all-particle spectrum at this energy has not been reported by previous measurements.
This feature therefore represents a new observational result of the present measurement.
It should be noted that the nominal flux model does not assume a spectral break in the all-particle spectrum at around 90\,TeV, as shown in Fig.\,\ref{fig:RGmodel}.

However, the presence and statistical significance of this second break are found to depend on the assumed primary flux model.
While the double-break structure is clearly favored when the nominal flux model is used, the significance of the second break is reduced when alternative flux models are adopted.
These systematic investigations are presented in the following sections.

\subsection{Systematic Uncertainties on the flux}
\label{sec:systematic}
The systematic uncertainties affecting the measured all-particle energy spectrum
are evaluated by varying key assumptions and analysis procedures.
The following sources are considered:
(i) the effect of the deviation in the hit detector distribution,
(ii) the number of iterations in the unfolding procedure,
(iii) atmospheric and detector-related variations,
(iv) the detector acceptance and reconstruction stability against zenith-angle variations,
(v) the choice of hadronic interaction models in the Monte Carlo simulation, and
(vi) the assumed primary cosmic-ray flux model.
These sources are treated as independent.
For each energy bin, the total systematic uncertainty is obtained by adding the individual contributions in quadrature.

\begin{figure*}
\begin{subfigure}{\textwidth}
\vspace{-2.5mm}
\begin{minipage}[l]{0.495\hsize}
\includegraphics[width=0.95\linewidth]{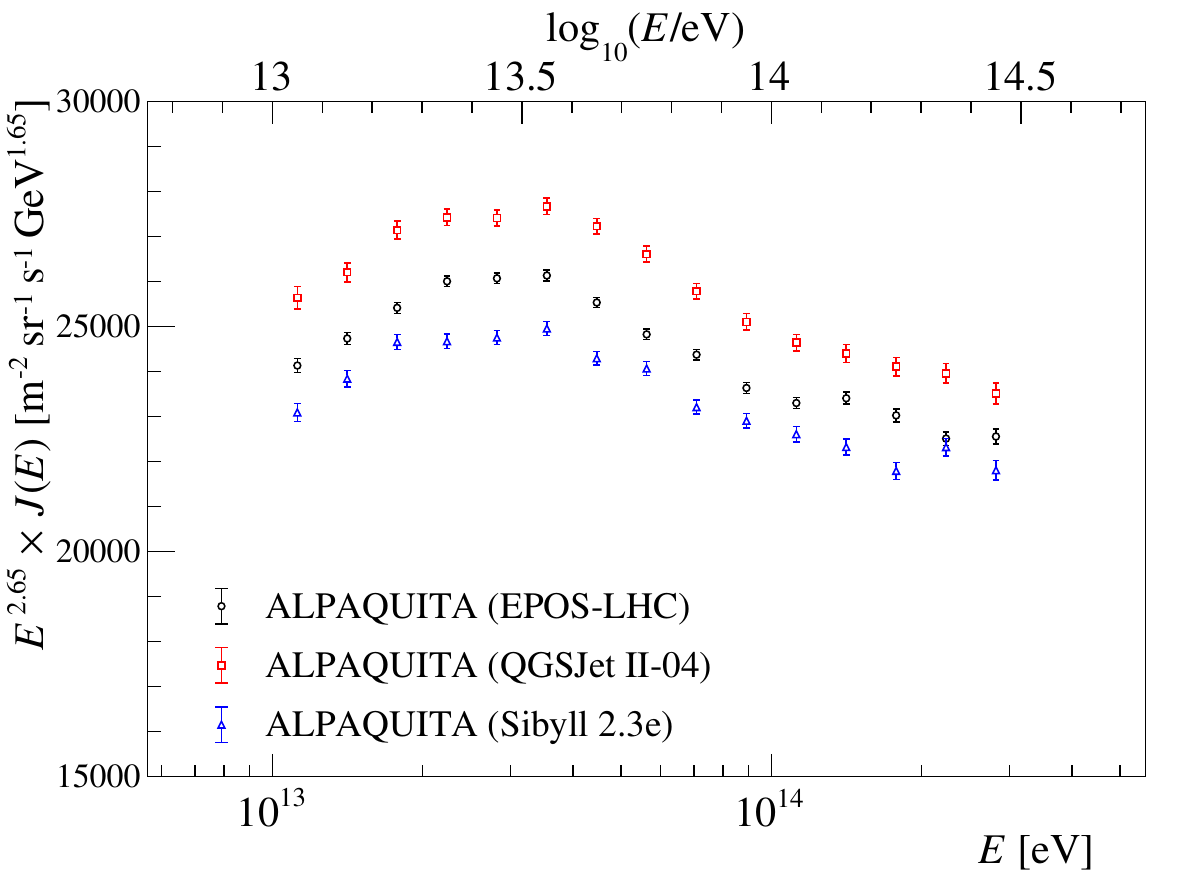}
\subcaption{Hadronic interaction model dependence}
\label{fig:interactionDependence}
\end{minipage}
\hfill
\begin{minipage}[r]{0.495\hsize}
\includegraphics[width=0.95\linewidth]{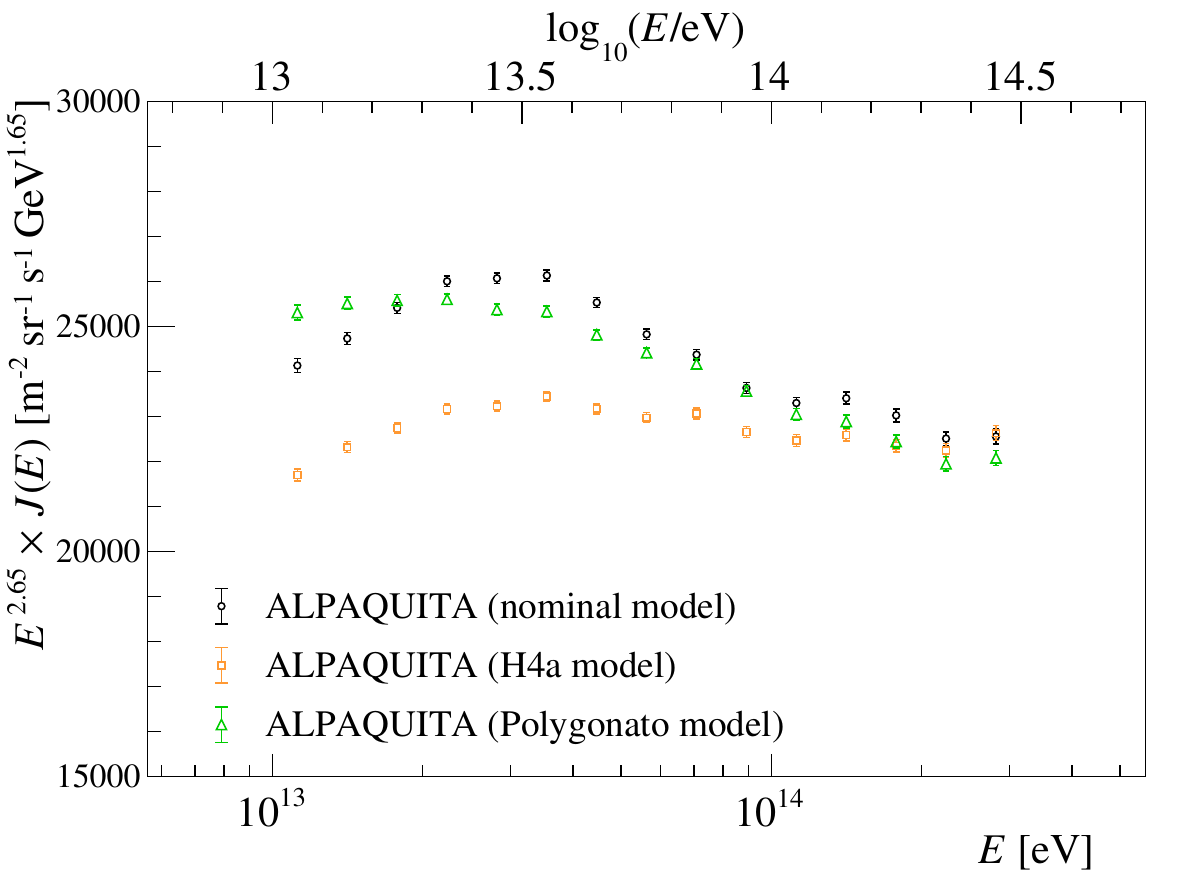}
\subcaption{CR flux model dependence}
\label{fig:fluxModelDependence}
\end{minipage}
\end{subfigure}
\caption{\justifying{Comparison of the all-particle energy spectra reconstructed using different (a) hadronic interaction models and (b) primary CR flux models.
The spectrum obtained with \textsc{EPOS-LHC} and the nominal flux model (black open circles) is shown in both panels, together with those reconstructed using \textsc{QGSJet\,II-04} and \textsc{Sibyll\,2.3e} in the left panel, and using the Polygonato and H4a flux models in the right panel.
}}
\label{fig:modelDependence}
\end{figure*}

\paragraph{Effect of the high-multiplicity deviation}
To evaluate the possible impact of the deviation discussed in Sec.\,\ref{sec:datamc}, 
an additional selection criterion was applied by restricting the number of hit detectors to 50 or fewer. 
The all-particle energy spectrum was then reconstructed using the same analysis procedure as in the nominal case.
As a result, a visible difference appears only in the highest two energy bins.
Even in these bins, the deviation from the nominal {flux} is at most 1\%.

\paragraph{Unfolding iterations}
The number of iterations in the unfolding was varied from three to seven,
while four iterations are used as the default calculation.
The resulting variation in the reconstructed flux is within 1\% over the entire energy range, and the significance of the second spectral break remains unchanged.

\paragraph{Time-dependent atmospheric and Detector-related variations}
In general, the scintillator light yield and PMT gain exhibit a negative correlation with temperature, and variations in atmospheric pressure affect the development and attenuation of air showers.
These effects can lead to changes in the detector response and shower size at the observation level, and consequently may bias the reconstructed shower energy.
To evaluate the impact of such detector-related and atmospheric variations, the all-particle flux was calculated on a monthly basis using the same analysis procedure.
The resulting variation in the reconstructed flux is at most 1.5\%, and no change in the statistical significance of the second spectral break is observed.

\paragraph{Detector acceptance and reconstruction stability check}
The measured all-particle spectrum may exhibit a dependence on the zenith angle due to variations in the atmospheric depth traversed by air showers, potentially leading to systematic differences in the detector acceptance and energy estimation.
To evaluate the stability of the detector acceptance and reconstruction procedure against such effects, the dataset is divided into three independent zenith angle intervals with equal solid angle coverage,
$0^\circ < \theta < 22.8^\circ$,
$22.8^\circ < \theta < 32.4^\circ$, and
$32.4^\circ < \theta < 40.0^\circ$,
and the energy spectrum is reconstructed separately for each subsample.

Figure\,\ref{fig:zenithAngleDependenceSpectrum} in Appendix\,\ref{app:zenith} shows the reconstructed all-particle spectra for the three zenith angle intervals together with the spectrum obtained using the full zenith angle range.
The deviations observed among the spectra remain within $+4.8\%$ and $-3.7\%$ over the entire energy range, indicating that the detector acceptance and reconstruction procedure are stable against variations in zenith angle.
The second spectral break is consistently observed in all zenith angle intervals.

\paragraph{Hadronic interaction model dependence}
To assess the systematic uncertainty associated with the choice of hadronic interaction model, the full analysis chain was repeated using alternative interaction models.
Specifically, the energy estimation, acceptance calculation, and unfolding procedure were independently performed with \textsc{QGSJet\,II-04} and \textsc{Sibyll\,2.3e}, and the resulting all-particle spectra were compared with the nominal result obtained using \textsc{EPOS-LHC}.
The reconstructed flux exhibits an energy-dependent variation, with deviations remaining within $+7.2\%$ and $-6.1\%$ over the energy range considered, as shown in Fig.\,\ref{fig:interactionDependence}.

Because ALPAQUITA observes air showers close to the shower maximum over the energy range investigated in this work, the measured shower size is dominated by the electromagnetic component.
Since the predicted electromagnetic shower size depends on the hadronic interaction model, the conversion from the measured shower size to the primary energy also becomes model dependent.
Such a tendency has also been demonstrated in previous simulation studies at a comparable observation altitude~\cite{Parsons2019}.
This provides a qualitative explanation for the differences among the interaction models shown in Fig.~\ref{fig:interactionDependence}.

Despite these differences in the absolute flux normalization and shape, the presence and statistical significance of the second spectral break are preserved for all tested interaction models.

\paragraph{Primary flux model assumption}
To evaluate the systematic uncertainty associated with the assumed primary flux model, the entire analysis chain, including energy estimation, acceptance calculation, and unfolding, was repeated using alternative flux models.
In this evaluation, the high-energy hadronic interaction model was fixed to \textsc{EPOS-LHC}.
Among the systematic sources considered in this work, the choice of the primary flux model has the largest impact on the reconstructed spectrum and on the significance of the second spectral break.
\add{As shown in Fig.\,\ref{fig:acceptance}, the detector acceptance exhibits a clear dependence on the primary species below 100\,TeV, while the differences become smaller at higher energies.
Consequently, the all-particle acceptance depends on the assumed primary composition, contributing to the flux model dependence of the measured spectrum.
}
As shown in Fig.\,\ref{fig:fluxModelDependence}, the resulting difference in the measured all-particle spectrum exhibits a clear energy dependence, reflecting model-dependent assumptions on the primary composition and energy spectra.
The deviation in the flux reaches up to $-10.9\%$ and $+6.4\%$ relative to the nominal result over the energy range considered.
The implications of this model dependence, particularly for the second spectral break, are discussed in detail in the following section.

\begin{figure*}
\begin{subfigure}{\textwidth}
\vspace{-2.5mm}
\begin{minipage}[l]{0.495\hsize}
\includegraphics[width=0.95\linewidth]{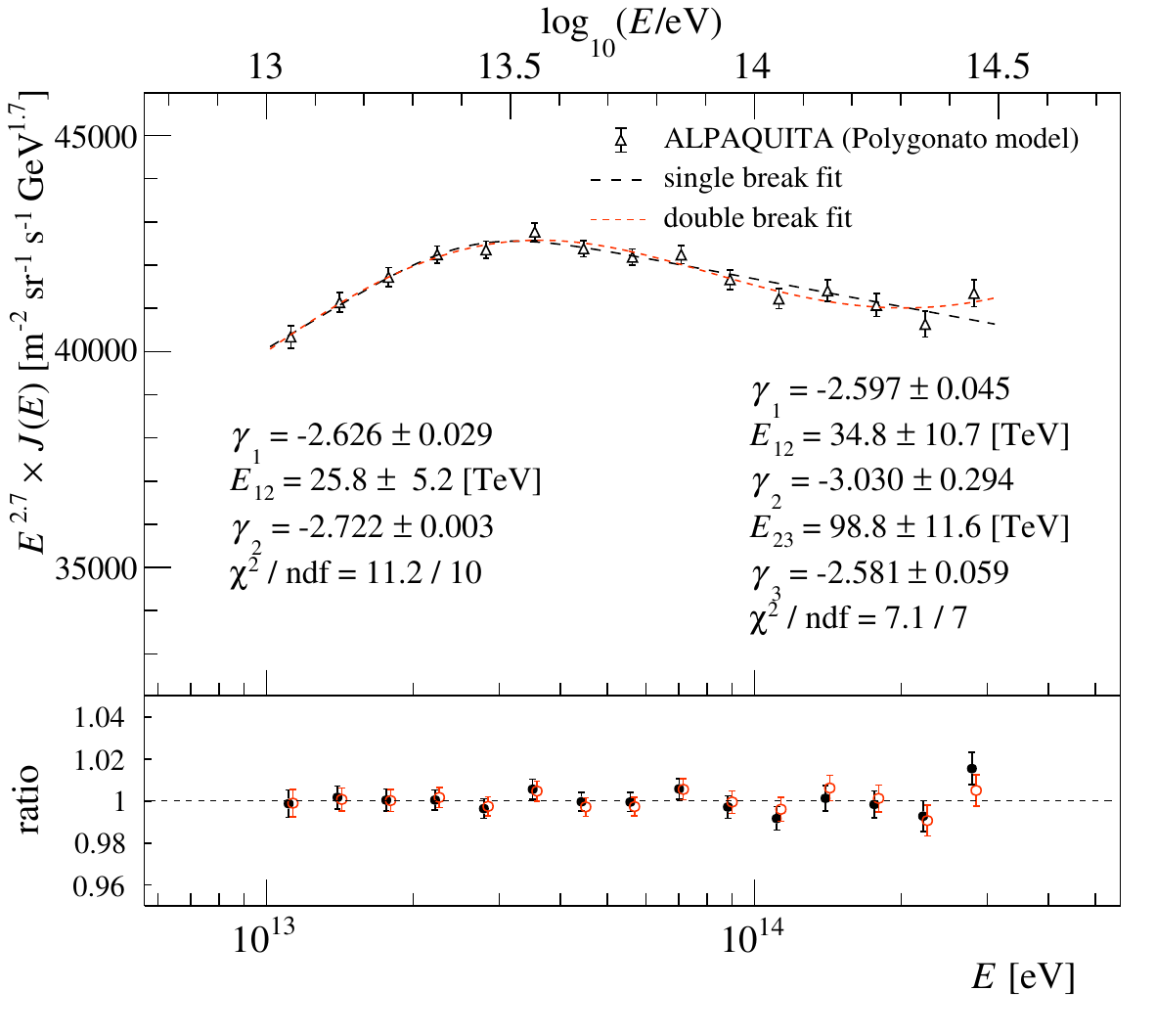}
\vspace{-2mm}
\subcaption{Polygonato model}
\label{fig:PolygonatoModelFit}
\end{minipage}
\hfill
\begin{minipage}[r]{0.495\hsize}
\includegraphics[width=0.95\linewidth]{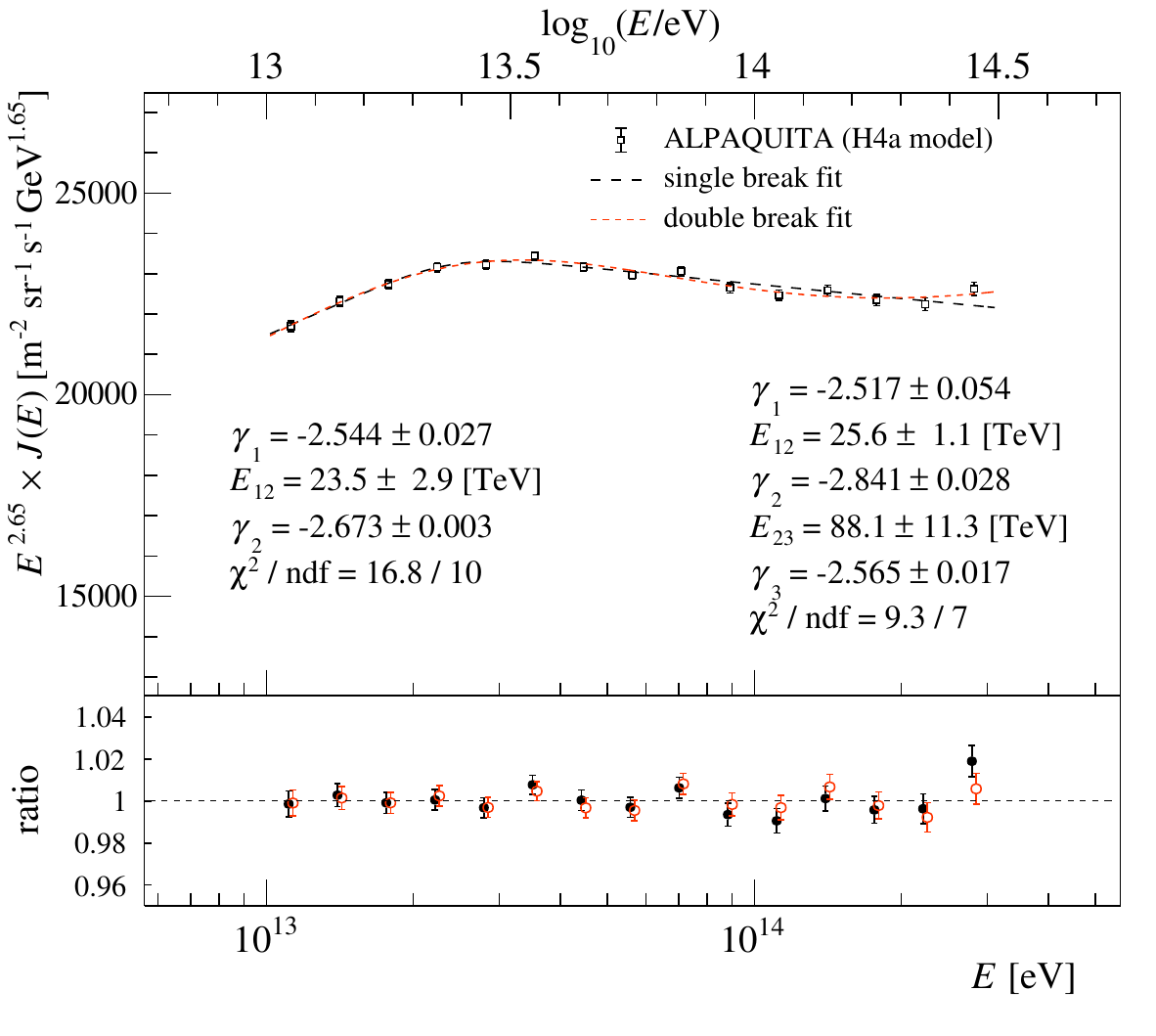}
\vspace{-2mm}
\subcaption{H4a model}
\label{fig:H4aModelFit}
\end{minipage}
\end{subfigure}
\caption{\justifying{
All-particle cosmic-ray energy spectra reconstructed using alternative primary flux models:
(a) the Polygonato model and (b) the H4a model.
The spectra are shown together with single-break and double-break power-law fits.
The best-fit parameters for each fit are indicated in the corresponding panels.
The lower panels show the ratio between the measured spectrum and the fitted curves.
For readability, the data points are slightly shifted in energy.
In panel (a), the spectrum is multiplied by $E^{2.7}$, while in panel (b) it is multiplied by $E^{2.65}$ for improved visualization.
}}
\label{fig:spectrumFitModelDependence}
\end{figure*}

The maximum contributions from the individual sources of systematic uncertainty are summarized in Table~\ref{tab:systematic_uncertainties}.
The total systematic uncertainty is evaluated in each energy bin by adding these contributions in quadrature.

\begin{table}[h]
  \caption{\justifying{
  Summary of the systematic uncertainties considered in this work. The listed values represent the largest positive and negative relative deviations in the reconstructed flux over the analyzed energy range.}}
  \label{tab:systematic_uncertainties}
  \centering
  \begin{tabular}{lc}
    \hline\hline
    Source & Maximum uncertainty \\ 
    \hline
    High-multiplicity events  & $\leq 1.0\%$ \\
    Unfolding iterations  & $\leq 1.0\%$ \\
    Atmosphere and detector response  & $\leq 1.5\%$ \\
    Zenith-angle dependence  & $-3.7\%$ to $+4.8\%$ \\
    Hadronic interaction model   & $-6.1\%$ to $+7.2\%$ \\
    Primary flux model  & $-10.9\%$ to $+6.4\%$ \\
    \hline
    Total   &  $-12.5\%$ to $+9.0\%$ \\
    \hline\hline
  \end{tabular}
\end{table}

\subsection{Discussion}
\label{sec:discussion}
The all-particle spectrum measured with the ALPAQUITA array exhibits a clear deviation from a single-broken power-law behavior, with a second spectral break appearing at around 90\,TeV.
As demonstrated in Sec.\,\ref{sec:systematic}, this feature remains significant when major sources of systematic uncertainty are varied, such as the number of unfolding iterations, atmospheric pressure and temperature effects, the selection of the zenith angle range, and the choice of hadronic interaction model.
This robustness implies that the observed structure is not driven by detector-related effects, unfolding-related systematic effects, or uncertainties in air shower simulations.

In contrast, the significance of the second spectral break shows a significant dependence on the assumed primary cosmic-ray flux model.
This behavior reflects an intrinsic feature of the present measurement.
The energy range covered by this analysis corresponds to a regime where the detector acceptance is still increasing with energy and has not yet reached a full plateau.
As a result, the energy estimation, acceptance evaluation, and unfolding procedure retain a sensitivity to the assumed primary energy spectra and composition encoded in the flux model used as a prior.

\begin{figure*}[t]
\centering
\includegraphics[width=\linewidth]{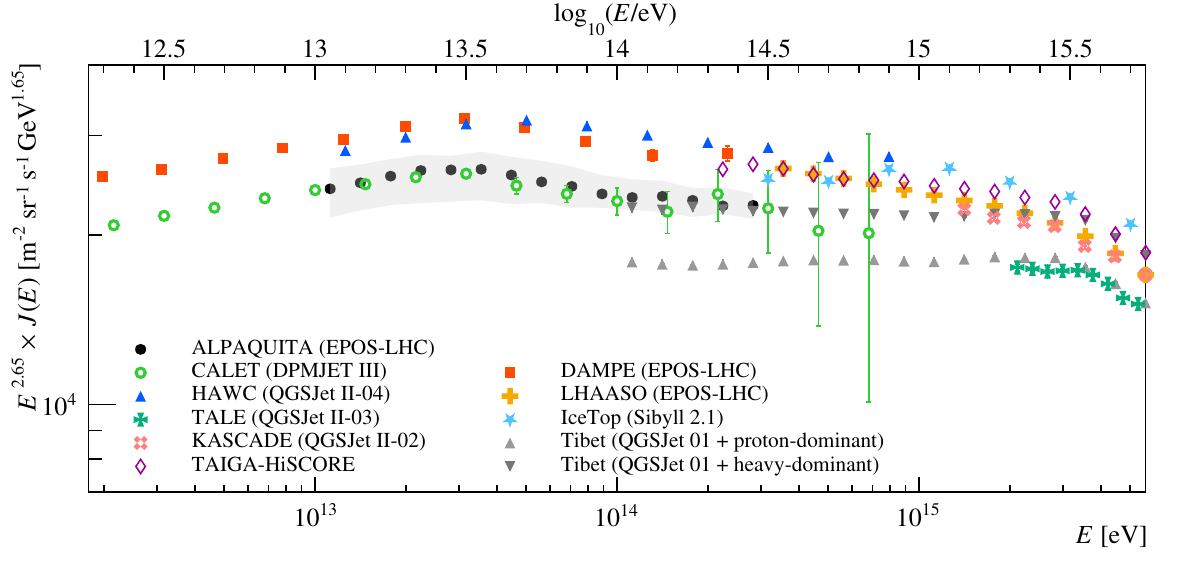}
\caption{\justifying{Comparison of the all-particle cosmic-ray energy spectrum measured by this work with results from other experiments\,\citep{bib:CALETall, bib:DAMPEall, bib:HAWC, bib:LHAASOall, TIBETIII:2008qon, TelescopeArray:2018bya, IceCube:2020yct, bib:KASCADE2013, bib:TAIGA-HiSCORE}.
\add{The ALPAQUITA spectrum is the same as that shown in Fig.\,\ref{fig:spectrumE27wFit}, evaluated assuming the nominal flux model described in Sec.\,\ref{sec:sim}.}
For each experiment, the hadronic interaction model adopted in the corresponding analysis is indicated next to the experiment name.
For the Tibet measurements, the assumed primary flux model is also specified.
}}
\label{fig:spectrumComparison}
\end{figure*}

This dependence is illustrated in Fig.\,\ref{fig:spectrumFitModelDependence}, where the all-particle spectra reconstructed using the Polygonato or H4a flux models are shown together with the corresponding single-break and double-break fits.
The first break in the tens-of-TeV region remains present for all primary flux models examined in this work.
In particular, the input all-particle spectrum of the Polygonato model does not contain a corresponding break around $30$\,TeV, whereas the spectrum reconstructed using this model still exhibits a first spectral break.
This demonstrates that the first break observed in the reconstructed spectrum is not simply introduced by a corresponding feature assumed in the input flux model.
In contrast, for both the Polygonato and H4a models, the overall fit quality does not exhibit a strong preference for the double-break scenario over the single-break scenario.
Although a weak spectral structure is visible around 90\,TeV in both cases, its statistical significance is limited, and the improvement in the fit quality remains marginal.

Appendix~\ref{app:fluxModel} presents a comparison between the predicted primary and all-particle spectra by the Polygonato and H4a flux models and recent measurements by DAMPE and LHAASO.
As shown in Fig.\,\ref{fig:appModels}, the Polygonato and H4a models do not fully reproduce the detailed spectral features observed in the direct and indirect measurements in the tens to hundreds of TeV range.
In particular, these models lack the recently reported spectral re-hardening feature, which is incorporated in the nominal flux model used in this work.

Consequently, the first spectral break is robust against the primary flux models examined in this work, whereas the statistical preference for the second break around $90$\,TeV depends more strongly on the assumed energy spectra and relative contributions of the individual primary mass components.
Therefore, the second break reported in this work is interpreted as a model-dependent but physically meaningful structure, revealed for the first time under the most realistic current assumptions for the primary cosmic-ray flux.

To examine the spectral features, such as the positions of spectral breaks and the spectral indices, our result is compared with all-particle energy spectra reported by other experiments covering overlapping or adjacent energy ranges.
Figure\,\ref{fig:spectrumComparison} shows a comparison of the ALPAQUITA all-particle energy spectrum with those measured by CALET\,\citep{bib:CALETall}, DAMPE\,\citep{bib:DAMPEall}, HAWC\,\citep{bib:HAWC}, Tibet\,\citep{TIBETIII:2008qon}, LHAASO\,\citep{bib:LHAASOall}, TALE\,\citep{TelescopeArray:2018bya}, IceTop\,\citep{IceCube:2020yct}, KASCADE\,\citep{bib:KASCADE2013}, and TAIGA-HiSCORE\,~\citep{bib:TAIGA-HiSCORE}.
The gray band shown for the ALPAQUITA spectrum represents the total systematic uncertainty.

\begin{figure*}[t]
\centering
\includegraphics[width=\linewidth]{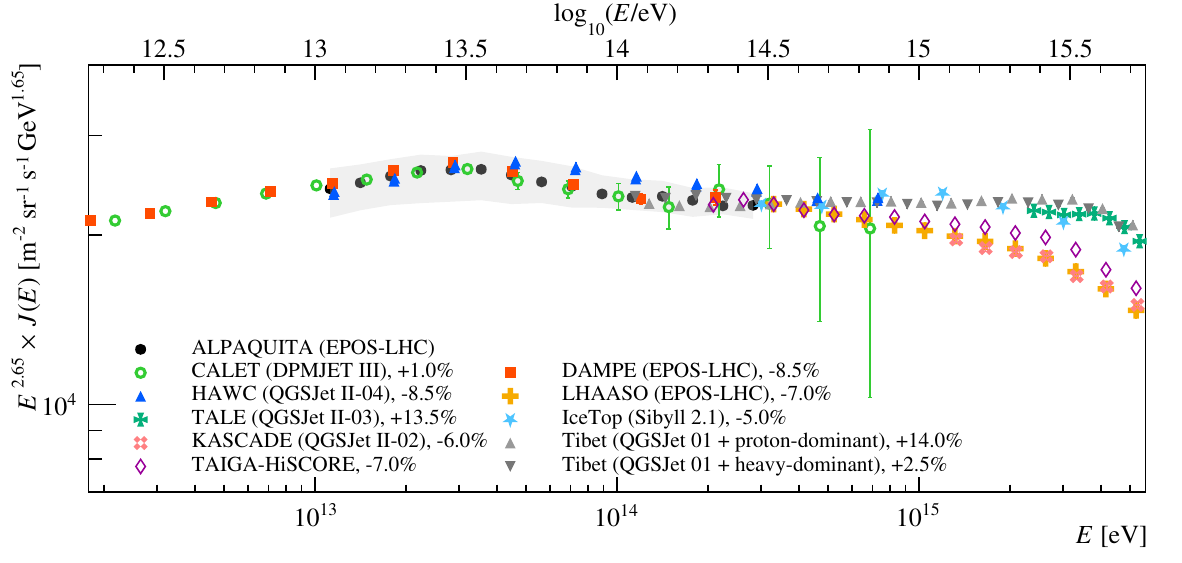}
\caption{\justifying{Comparison of the all-particle cosmic-ray energy spectrum measured by this work with results from other experiments after the energy rescaling. The corresponding rescaling factor is next to the experiment name.
}}
\label{fig:spectrumComparisonScaled}
\end{figure*}

To facilitate a detailed comparison, Fig.\,\ref{fig:spectrumComparisonScaled} shows the same dataset after applying energy shifts to the spectra reported by other experiments.
These shifts are introduced solely for the purpose of comparing the spectral shapes and characteristic features, and do not represent corrections based on the quoted energy-scale uncertainties of the individual experiments.
For experiments with sufficient energy overlap and a clearly observed first spectral break, such as CALET, DAMPE, and HAWC, the energy shifts were evaluated by aligning the absolute flux at the first spectral break to that of the ALPAQUITA spectrum.
For the remaining experiments, the energy shifts were determined by aligning the absolute flux normalization to the ALPAQUITA spectrum at $E = 10^{14.5}$\,eV.
As indicated in Fig.\,\ref{fig:spectrumComparisonScaled}, the resulting energy scaling factors range from -8.5\% to +14.0\%.

{Before applying any energy-scale shift,} the spectra reported by CALET and Tibet are consistent with the {ALPAQUITA} measurement when the systematic uncertainties of the experiments are taken into account.
After applying an energy shift of $+1\%$ to the CALET spectrum, the positions of the first spectral break as well as the spectral indices below and above the break agree remarkably well, as seen in Fig.\,\ref{fig:spectrumComparisonScaled}.

When an energy shift of $-8.5\%$ is applied to the DAMPE spectrum, a much improved agreement in the spectral structure is observed.
After the shift, the positions of the first spectral break, as well as the spectral indices below and above the break, become consistent with those obtained in this work.

In contrast, the comparison with the HAWC spectrum reveals a different behavior.
Even after applying an energy shift of $-8.5\%$, the break energy reported by HAWC remains systematically higher than that observed in this work, in contrast to the cases of CALET and DAMPE.
Although a larger energy shift could in principle be applied to match the break energies, it would simultaneously reduce the overall flux, leading to a larger disagreement.
This indicates that the difference cannot be fully attributed to a simple energy-scale offset and may reflect differences in the reconstructed spectral structure or underlying analysis assumptions.

In addition, the spectral indices above $10^{14}$\,eV provide further insight into the global structure of the all-particle spectrum.
As shown in Figs.\,\ref{fig:spectrumComparison} and \ref{fig:spectrumComparisonScaled}, the reported all-particle spectra can be broadly classified into two groups based on their spectral slopes in this energy range.

The results from Tibet, IceTop, and TALE exhibit spectral indices of approximately $-2.65$, whereas those from LHAASO, KASCADE, and TAIGA-HiSCORE show systematically softer spectra with indices close to $-2.75$.
The spectral index measured in this work, $\gamma = -2.693 \pm 0.007$, lies between these two values.
Although the difference between the reported slopes is only about $0.1$, it becomes clearly visible in the scaled comparison, indicating a difference among the measurements.

For each experiment, systematic uncertainties associated with the choice of hadronic interaction model have been evaluated.
However, these uncertainties are generally dominated by shifts in the absolute energy scale, and there have been no reports indicating that the choice of interaction model leads to significant changes of the spectral index itself.
Therefore, the observed difference in the spectral slopes is unlikely to be explained solely by interaction-model-related systematics.

This tension also does not appear to be associated with the experimental technique used to measure air showers.
ALPACA, Tibet, LHAASO, and KASCADE employ surface particle detector arrays, while TALE and TAIGA-HiSCORE rely on optical measurements of Cherenkov photons.
IceTop, although based on a surface detector array, utilizes ice-Cherenkov tanks with a detector configuration different from the other surface arrays.
Despite these differences, the grouping of the spectral indices does not follow a clear classification based on the air shower detection method.

On the other hand, it should be noted that the primary flux models adopted in the analyses are not uniform across the different experiments.
Differences in the assumed primary spectra and composition may therefore contribute to the observed spread in the measured spectral indices, and should be taken into account when interpreting the discrepancies among the measurements.

Finally, it is important to consider whether a similar second spectral break is visible in direct measurements.
For CALET, the current statistical uncertainty at energies above several tens of TeV remains limited.
As a result, it is difficult to assess the presence or absence of a second spectral break with the presently available data, and the spectrum above the first break is consistent with both single- and double-break scenarios within statistical uncertainties.

In contrast, the DAMPE spectrum extends to higher energies with comparatively smaller statistical uncertainties.
Although the highest-energy bins are still limited in statistics, the DAMPE data show a hint of a spectral hardening above the first break.
While this feature is not statistically significant and is driven by the data point in the last energy bin, it is qualitatively compatible with the presence of a second spectral break around $\sim\,90$\,TeV suggested by this measurement.
Further confirmation of this structure will require increased statistics from direct measurements in the multi–10\,TeV to 100\,TeV range.

A physical interpretation of the second spectral break can be discussed in connection with the energy-dependent contributions of individual primary components.
In the energy range from $10^{12}$ to $10^{15}$\,eV, the relative flux contributions of protons and helium are known to vary significantly, with multiple crossovers between the two components in terms of absolute flux, as shown in Fig.\,\ref{fig:RGmodel}.
As a consequence, the combined $p+\mathrm{He}$ spectrum exhibits several spectral structures.

In particular, a spectral hardening of the $p+\mathrm{He}$ component around 100\,TeV has been reported by DAMPE\,\citep{bib:DAMPEp+He} and LHAASO\,\citep{bib:LHAASOlight}.
At these energies, the $p+\mathrm{He}$ component constitutes a substantial fraction of the total cosmic-ray flux.
It is therefore natural that a hardening feature in the dominant light-component spectrum leads to a corresponding structure in the all-particle spectrum.
Within this context, the second spectral break observed in this work may be related to the hardening of the $p+\mathrm{He}$ component.

\section{Conclusion}
\label{sec:conclusion}
We have presented a measurement of the all-particle cosmic-ray energy spectrum in the energy range from 10\,TeV to 300\,TeV using the ALPAQUITA air shower array.
The spectrum was reconstructed using energy estimation, acceptance evaluation, and unfolding based on detailed Monte Carlo simulations.

The measured spectrum exhibits a clear deviation from a single broken power-law behavior.
In addition to the well-known spectral softening around 30\,TeV, a second spectral break is observed at an energy of approximately 90\,TeV.
A double-break power-law model provides a significantly improved description of the data compared to a single-break model when the nominal primary flux model is adopted.

A comprehensive study of systematic uncertainties was performed by varying key analysis assumptions.
The second spectral break remains statistically significant against variations in the unfolding procedure, atmospheric and detector-related effects, the selection of the zenith angle range, and the choice of hadronic interaction model in the Monte Carlo simulation.
These results indicate that the observed structure is not driven by detector effects, unfolding artifacts, or air shower modeling uncertainties.

In contrast, the significance of the second spectral break shows a strong dependence on the assumed primary cosmic-ray flux model.
This dependence arises because the present measurement is performed in an energy range where the detector acceptance has not yet reached a full plateau, resulting in a residual sensitivity to the assumed primary composition and spectral shapes used as priors.
Flux models that reproduce recent direct and indirect measurements more accurately lead to a clearer observation of the second break, while models that do not include these recent spectral features show only marginal evidence.

The all-particle spectrum measured in this work is compared with results reported by other experiments after applying relative energy shifts.
Good agreement is found in the location of the first spectral break as well as in the spectral indices below and above the break, particularly for direct measurements.
The spectral slope above $10^{14}$\,eV measured in this work is $\gamma=-2.69$, which lies between the harder spectra reported by Tibet, IceTop, and TALE and the softer spectra reported by LHAASO, KASCADE, and TAIGA-HiSCORE.
Although the difference among the reported slopes is small, differences in the assumed primary flux models and composition used in the analyses may contribute to the observed spread.

From a physical perspective, the second spectral break can be naturally interpreted in the context of recent observations of the light-component ($p+\mathrm{He}$) spectra.
Given the substantial contribution of light primaries to the all-particle flux in this energy range, such a hardening is expected to influence the all-particle spectrum.

In the full ALPACA configuration, an extension of the dynamic range of the surface detectors is planned to overcome the current saturation at particle densities of about 30, enabling reliable measurements in the PeV energy range.
This extension will allow the energy coverage to be expanded beyond 1\,PeV, making it possible to test whether an additional spectral break exists around $10^{14.5}$\,eV or whether the spectrum continues with an unchanged power-law behavior.

In addition, a partial densification of the array with a spacing of 7.5\,m will significantly enhance the detector acceptance at lower energies.
Furthermore, the start of operation of the underground muon detector array will provide sensitivity to the muonic component of air showers, allowing the separation of light and heavy primaries and enabling measurements of individual energy spectra for protons, helium, and heavier nuclei\,\citep{Imaizumi:2025ixt}.
These developments will make it possible to investigate the origin of the observed spectral structures, including the second break reported in this work, with significantly reduced model dependence and improved experimental constraints.


\setcounter{figure}{0}
\renewcommand{\thefigure}{A.\arabic{figure}}
\begin{figure*}
\begin{subfigure}{\textwidth}
\vspace{-2.5mm}
\begin{minipage}[l]{0.495\hsize}
\includegraphics[width=0.95\linewidth]{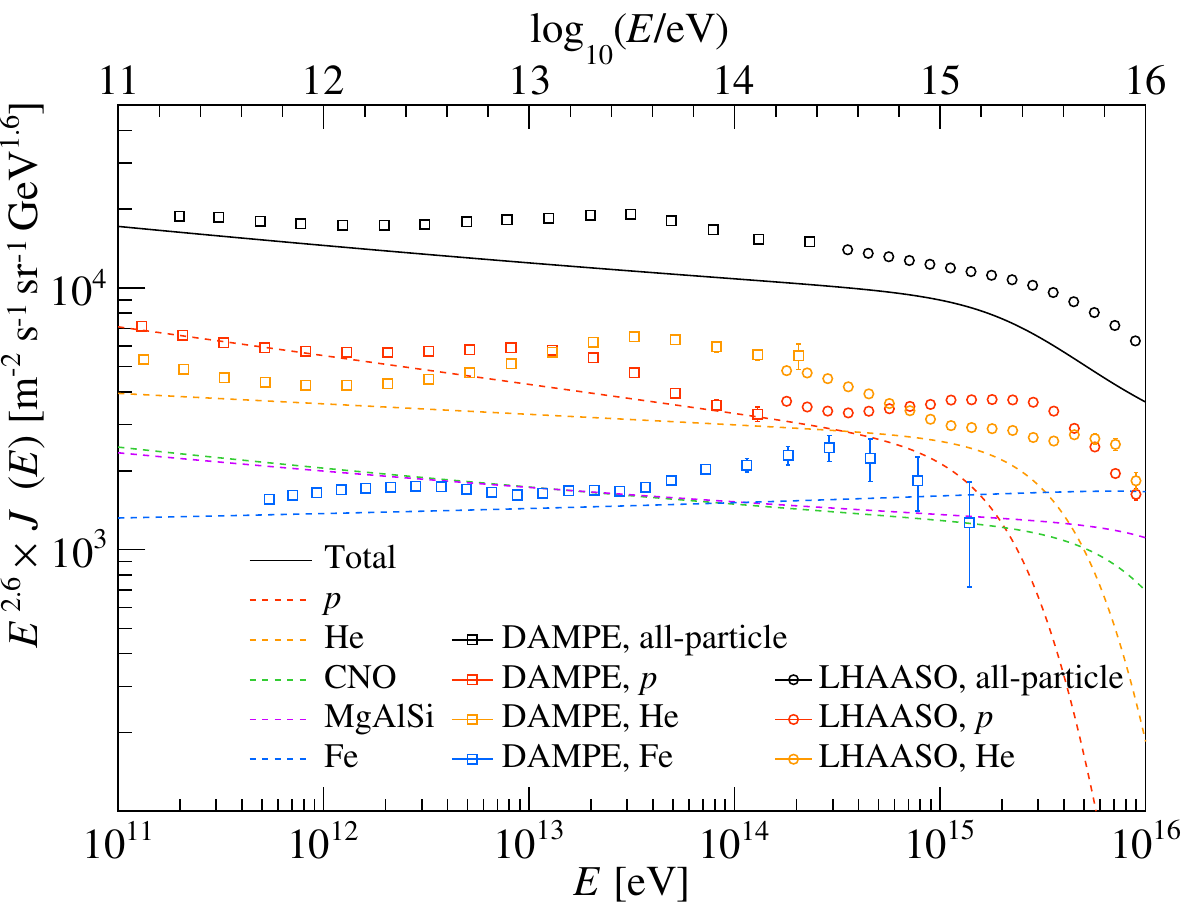}
\vspace{-2mm}
\subcaption{Polygonato model}
\label{fig:PolygonatoModel}
\end{minipage}
\hfill
\begin{minipage}[r]{0.495\hsize}
\includegraphics[width=0.95\linewidth]{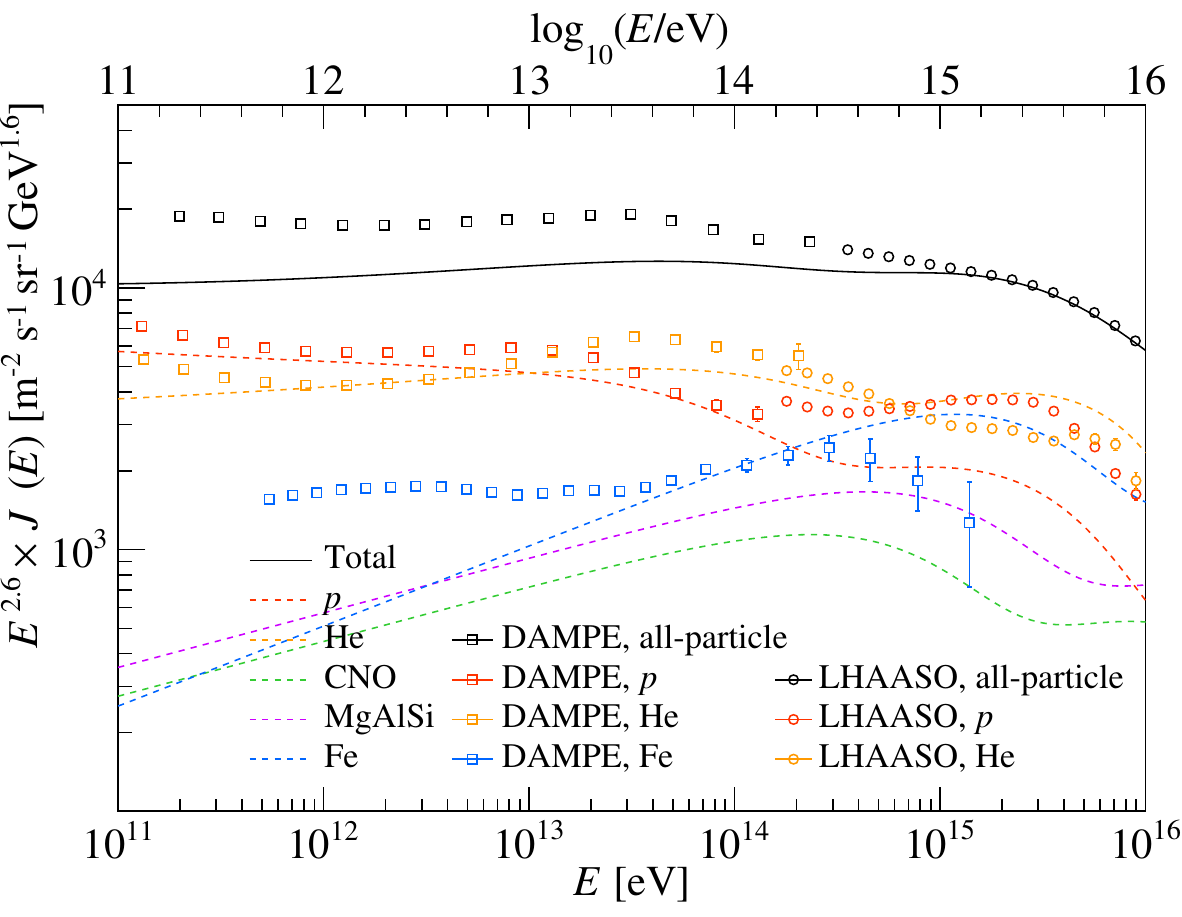}
\vspace{-2mm}
\subcaption{H4a model}
\label{fig:H4aModel}
\end{minipage}
\end{subfigure}
\caption{\justifying{Predicted cosmic-ray energy spectra based on the (a) Polygonato model and (b) H4a model. The all-particle spectrum and individual primary components (proton, helium, CNO, Mg--Al--Si, and iron), compared with direct measurements by DAMPE\,\citep{bib:DAMPEall, bib:DAMPE2025} and indirect measurements by LHAASO\,\citep{bib:LHAASOall, bib:LHAASOproton, bib:LHAASOlight} are shown.}}
\label{fig:appModels}
\end{figure*}

\begin{acknowledgments}
The ALPACA project is supported by the Japan Society for the
Promotion of Science (JSPS) through Grants-in-Aid for
Scientific Research (B) 19H01922,
Scientific Research (B) 20H01920, 
Scientific Research (S) 20H05640, 
Scientific Research (B) 20H01234, 
Scientific Research (B) 22H01234, 
Scientific Research (C) 22K03660, 
Scientific Research (A) 24H00220, 
{Scientific Research (S) 26K21722}, 
Specially Promoted Research 22H04912, 
Challenging Research (Pioneering) 24K21200
and {Early-Career Scientists 26K17167},
the LeoAtrox supercomputer located at the facilities of the Centro de An\'{a}lisis de Datos (CADS), CGSAIT, Universidad de Guadalajara, M\'{e}xico, and
by the joint research program of the Institute for Cosmic Ray Research (ICRR), The University of Tokyo.
Y.~Katayose is also supported by JSPS Open Partnership joint Research projects F2018, F2019.
K.~Kawata is supported by the Toray Science Foundation.  
E.~de~la~Fuente {and P.~Miranda} thanks
financial support from Inter-University Research Program of the
Institute for Cosmic Ray Research, The University of Tokyo, grant
{2026i-F-006 and 2026i-F-007}.
\end{acknowledgments}

\appendix
\section{Primary Flux Models Used for the Systematic Uncertainty Evaluation}
\label{app:fluxModel}

This appendix provides a description of the primary cosmic-ray flux models used to evaluate the systematic uncertainty associated with the flux model assumption, as referenced in the main text.
Two representative flux models, which differ in their parametrizations of elemental spectra and spectral features, are shown in Fig.\,\ref{fig:appModels}.
For each model, the elemental components and the resulting all-particle spectrum are compared with recent direct and air shower measurements from DAMPE\,\citep{bib:DAMPEall, bib:DAMPE2025} and LHAASO\,\citep{bib:LHAASOall, bib:LHAASOproton, bib:LHAASOlight}.
These flux models were used as alternative inputs to the simulation and analysis framework, and the differences in the reconstructed results obtained with each model were used to quantify the systematic uncertainty arising from the assumed primary flux.

\section{Cross-check with piecewise broken power-law fits}
\label{app:piecewiseFit}
To examine the dependence of the spectral features on the choice of the fitting function, we performed an additional fit using piecewise broken power-law functions.
In contrast to the smooth broken power-law function used in Eq.\,\ref{eq:spectrumFitFunction}, these functions do not include smoothness parameters.
The spectral index changes discontinuously at each break energy, while the flux normalization is constrained to be continuous across the break.

\begin{figure}[t]
\centering
\includegraphics[width=\linewidth]{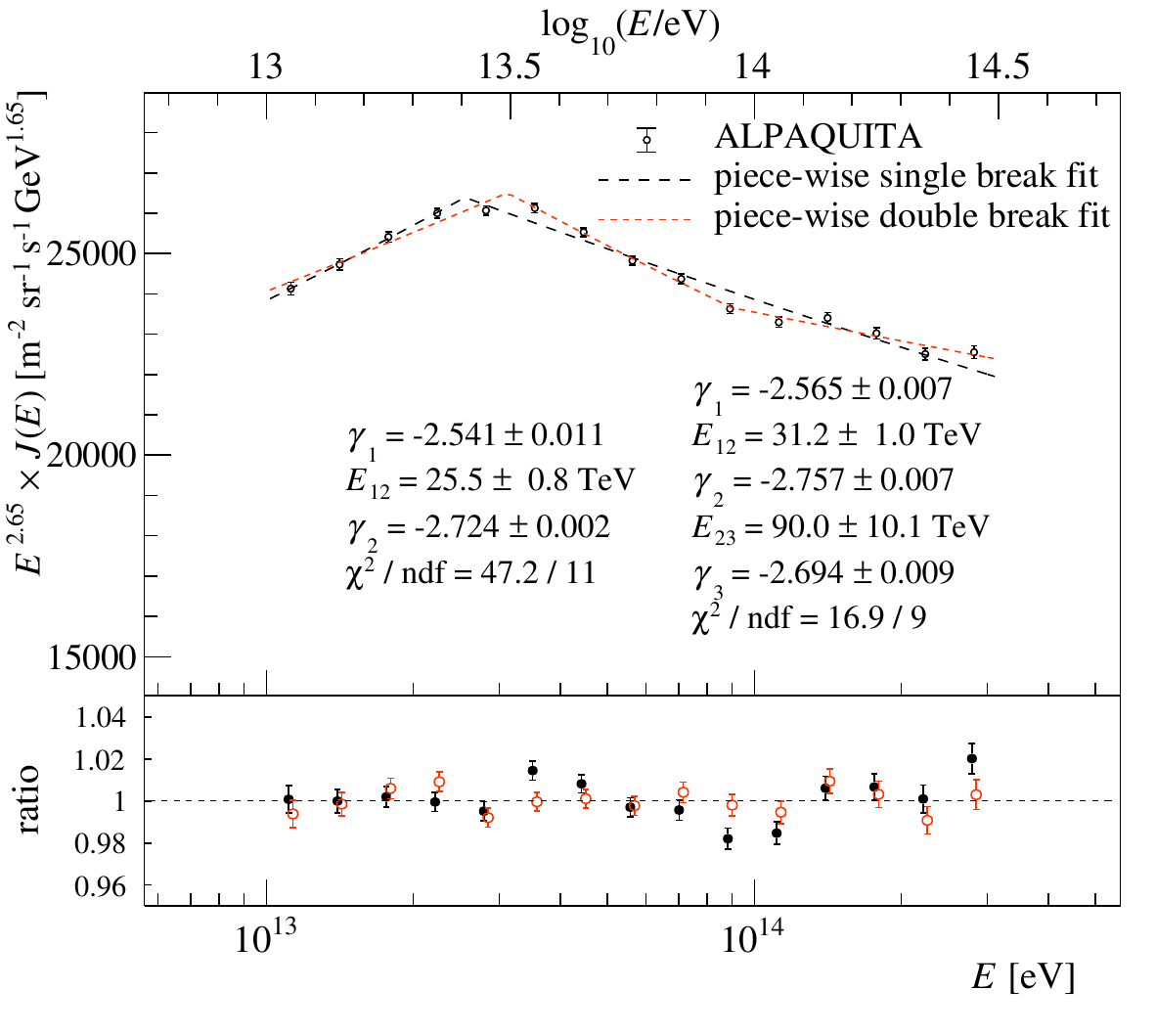}
\caption{\justifying{All-particle cosmic-ray energy spectrum fitted with piecewise broken power-law functions.
The spectrum is shown as $E^{2.65}J(E)$ as a function of the primary energy.
The dashed and dotted curves indicate the single-break and double-break fits, respectively.
The lower panel shows the ratio between the measured spectrum and each fitting function.}
}
\label{fig:piecewiseFit}
\end{figure}

The fit results are shown in Fig.~\ref{fig:piecewiseFit} and summarized in Table~\ref{tab:piecewiseFit}.
The piecewise single-break fit gives $E_{12}=25.5\pm0.8\,\mathrm{TeV}$ with $\chi^2/\mathrm{ndf}=47.2/11$.
The piecewise double-break fit gives $E_{12}=31.2\pm1.0\,\mathrm{TeV}$ and $E_{23}=90.0\pm10.1\,\mathrm{TeV}$ with $\chi^2/\mathrm{ndf}=16.9/9$.
Although the fit quality is worse than that obtained with the smooth broken power-law function, the characteristic break energies obtained with the piecewise fit are consistent with those obtained using Eq.\,\ref{eq:spectrumFitFunction}.

\begin{table}[h]
\centering
\caption{\justifying{Best-fit parameters obtained with the piecewise broken power-law functions. Uncertainties are statistical only.
}}
\label{tab:piecewiseFit}
\begin{tabular}{lcc}
\hline 
\hline
Parameter & Single break & Double breaks \\
\hline
$J_{0}$\,$^{\dagger}$ & $(5.987 \pm 0.037)\times 10^{-7}$ & $(6.044 \pm 0.032)\times 10^{-7}$ \\
\(\gamma_1\) & \(-2.541\pm0.011\) & \(-2.565\pm0.007\) \\
\(E_{12}\,[\mathrm{TeV}]\) & \(25.5\pm0.8\) & \(31.2\pm1.0\) \\
\(\gamma_2\) & \(-2.724\pm0.002\) & \(-2.757\pm0.007\) \\
\(E_{23}\,[\mathrm{TeV}]\) & -- & \(90.0\pm10.1\) \\
\(\gamma_3\) & -- & \(-2.694\pm0.009\) \\
\(\chi^2/\mathrm{ndf}\) & \(47.2/11\) & \(16.9/9\) \\
\hline \hline
\multicolumn{3}{l}{\rule{0pt}{3ex}$^{\dagger}$ In units of $\mathrm{m}^{-2}\,\mathrm{s}^{-1}\,\mathrm{sr}^{-1}\,\mathrm{GeV}^{-1}$.} \\
\end{tabular}
\end{table}

\section{Zenith angle dependence}
\label{app:zenith}
\begin{figure}[h]
\centering
\includegraphics[width=\linewidth]{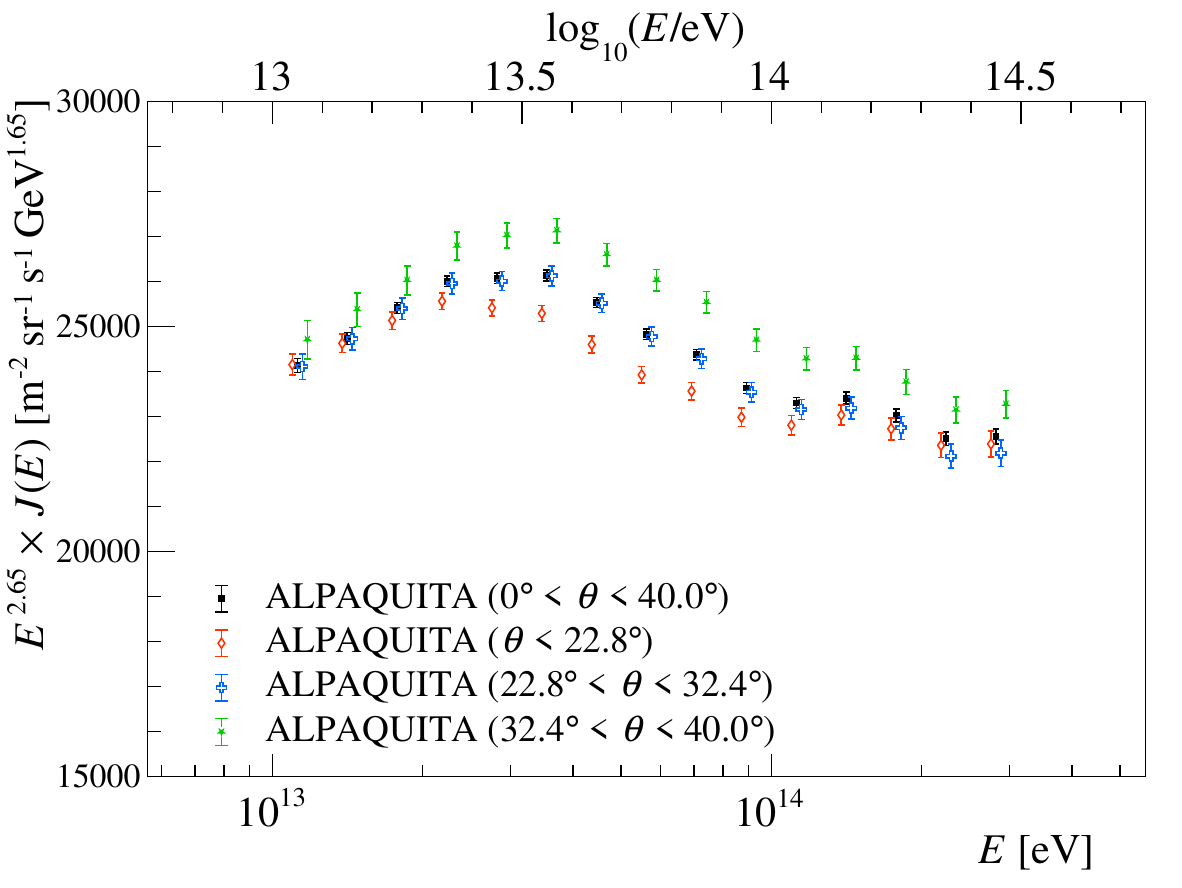}
\caption{\justifying{
Reconstructed all-particle energy spectra for three zenith angle intervals.
}}
\label{fig:zenithAngleDependenceSpectrum}
\end{figure}

The measured all-particle spectrum may exhibit a dependence on the zenith angle due to variations in the atmospheric depth traversed by air showers, which can potentially introduce systematic effects in the detector acceptance and energy estimation.
As a cross-check of such effects, the dataset is divided into three independent zenith angle intervals,
$0^\circ < \theta < 22.8^\circ$,
$22.8^\circ < \theta < 32.4^\circ$, and
$32.4^\circ < \theta < 40.0^\circ$,
and the energy spectrum is reconstructed separately for each subsample using the same analysis procedure.
Figure\,\ref{fig:zenithAngleDependenceSpectrum} shows the reconstructed all-particle spectra for the three zenith angle intervals together with the spectrum obtained using the full zenith angle range.

\renewcommand{\thetable}{A.\arabic{table}}
\setcounter{table}{0}
\section{Data table}
The measured all-particle spectrum in this work, together with the 1$\sigma$ statistical and systematic uncertainties, is summarized in Table\,\ref{table:datapoint}.

\begin{table*}
\begin{center}
\caption{\justifying{
Measured all-particle cosmic-ray energy spectrum obtained with the ALPAQUITA surface array.
The first column gives the energy bin in \(\log_{10}(E/\mathrm{eV})\), and the second column gives the number of unfolded events in each bin.
The third column gives the differential flux \(J(E)\), together with the \(1\sigma\) statistical uncertainty and the systematic uncertainty.
}}
\renewcommand{\arraystretch}{1.35}
\begin{tabular*}{0.8\textwidth}{@{\extracolsep{\fill}}l c c@{\,$\times$\,}@{\extracolsep{0pt}}l}
\hline
\hline
$\log_{10}(\it{E}/\rm{eV})$ & $\it{N}_{\rm{event}}$ & \multicolumn{2}{c}{$\it{J}$ [$\rm m^{-2}\,s^{-1}\,sr^{-1}\,GeV^{-1}$]} \\
\hline
$13.0$--$13.1$ & $6.833 \times 10^{7}$ & $(4.4673 \pm 0.0289 ^{+0.3881}_{-0.4964})$ & $10^{-7}$ \\
$13.1$--$13.2$ & $7.790 \times 10^{7}$ & $(2.4873 \pm 0.0139 ^{+0.1938}_{-0.2636})$ & $10^{-7}$ \\
$13.2$--$13.3$ & $8.352 \times 10^{7}$ & $(1.3884 \pm 0.0067 ^{+0.0995}_{-0.1549})$ & $10^{-7}$ \\
$13.3$--$13.4$ & $8.521 \times 10^{7}$ & $(7.7177 \pm 0.0356 ^{+0.5174}_{-0.9619})$ & $10^{-8}$ \\
$13.4$--$13.5$ & $8.084 \times 10^{7}$ & $(4.2033 \pm 0.0189 ^{+0.2457}_{-0.5117})$ & $10^{-8}$ \\
$13.5$--$13.6$ & $7.221 \times 10^{7}$ & $(2.2889 \pm 0.0102 ^{+0.1717}_{-0.2712})$ & $10^{-8}$ \\
$13.6$--$13.7$ & $6.189 \times 10^{7}$ & $(1.2149 \pm 0.0053 ^{+0.0935}_{-0.1360})$ & $10^{-8}$ \\
$13.7$--$13.8$ & $5.006 \times 10^{7}$ & $(6.4170 \pm 0.0293 ^{+0.5753}_{-0.5302})$ & $10^{-9}$ \\
$13.8$--$13.9$ & $3.909 \times 10^{7}$ & $(3.4227 \pm 0.0167 ^{+0.2926}_{-0.2836})$ & $10^{-9}$ \\
$13.9$--$14.0$ & $2.980 \times 10^{7}$ & $(1.8029 \pm 0.0093 ^{+0.1427}_{-0.0991})$ & $10^{-9}$ \\
$14.0$--$14.1$ & $2.262 \times 10^{7}$ & $(9.6557 \pm 0.0520 ^{+0.7400}_{-0.4806})$ & $10^{-10}$ \\
$14.1$--$14.2$ & $1.708 \times 10^{7}$ & $(5.2694 \pm 0.0301 ^{+0.3446}_{-0.3289})$ & $10^{-10}$ \\
$14.2$--$14.3$ & $1.271 \times 10^{7}$ & $(2.8160 \pm 0.0175 ^{+0.1460}_{-0.1836})$ & $10^{-10}$ \\
$14.3$--$14.4$ & $8.971 \times 10^{6}$ & $(1.4956 \pm 0.0099 ^{+0.1167}_{-0.0506})$ & $10^{-10}$ \\
$14.4$--$14.5$ & $6.592 \times 10^{6}$ & $(8.1413 \pm 0.0582 ^{+0.4145}_{-0.4349})$ & $10^{-11}$ \\
\hline
\hline
\end{tabular*}
\label{table:datapoint}
\end{center}
\end{table*}